\documentclass[aps,pra,reprint,superscriptaddress,floatfix,longbibliography,nofootinbib]{revtex4-2}
\usepackage[T1]{fontenc}
\usepackage{lmodern,amsmath,amssymb,graphicx,booktabs}
\usepackage{xcolor}
\usepackage{microtype}
\usepackage{etoolbox}

\makeatletter
\patchcmd{\section}{0.8cm \@plus1ex \@minus .2ex}
  {16pt plus 3pt minus 2pt}{}{}
\patchcmd{\section}{0.5cm}{9pt plus 2pt minus 1pt}{}{}
\patchcmd{\subsection}{.8cm \@plus1ex \@minus .2ex}
  {13pt plus 3pt minus 2pt}{}{}
\patchcmd{\subsection}{.5cm}{8pt plus 2pt minus 1pt}{}{}
\makeatother
\usepackage[colorlinks=true,allcolors=blue!50!black,
  pdftitle={Mechanical entanglement in uniformly driven optomechanical arrays},
  pdfauthor={Muhammad Warsham Qaisar and M. Tahir Naseem}]{hyperref}
\begin{document}
\flushbottom
\lefthyphenmin=2
\righthyphenmin=3
\setlength{\textfloatsep}{13pt plus 3pt minus 2pt}
\setlength{\dbltextfloatsep}{14pt plus 3pt minus 2pt}
\setlength{\abovecaptionskip}{7pt}
\clubpenalty=5000
\widowpenalty=5000
\setcounter{dbltopnumber}{1}
\title{Mechanical entanglement in uniformly driven optomechanical arrays}
\author{Muhammad Warsham Qaiser}
\affiliation{Faculty of Basic Sciences, Ghulam Ishaq Khan Institute of Engineering Sciences and Technology, Topi 23640, District Swabi, Khyber Pakhtunkhwa, Pakistan}
\author{M. Tahir Naseem}
\email{mnaseem16@ku.edu.tr}
\affiliation{Faculty of Basic Sciences, Ghulam Ishaq Khan Institute of Engineering Sciences and Technology, Topi 23640, District Swabi, Khyber Pakhtunkhwa, Pakistan}
\affiliation{National Center for Quantum Computing, University of Engineering and Technology Narowal, 10 km Muridke Road, Near Adda Siraj, Narowal, Pakistan}
\begin{abstract}
Can understanding how mechanical entanglement arises in small optomechanical arrays guide its generation in larger ones? We study arrays of optomechanical cavities coupled through photon hopping and driven by identical coherent fields and parametric pumps. In a three-site ring, photon hopping separates the collective optical resonances. As a result, the same pump squeezes the collective modes of mechanical motion by different amounts and along different directions. When these modes combine at individual sites, the differences in their fluctuations can generate correlations strong enough to entangle neighbouring resonators. Since entanglement varies during a pump cycle, we compare its minimum value at two pump strengths. In the three-site array, the stronger pump yields the larger minimum. At this pump strength, pairwise and genuine tripartite entanglement coexist at every sampled phase. As the array grows, additional collective modes contribute to local fluctuations but can partially cancel one another's contributions to correlations between neighbours. We show how this interplay can cause stronger pumping to reduce entanglement. At the higher pump strength in six- and seven-site rings, each resonator remains entangled with its two neighbours jointly, although all three pairs within this group are separable. Nearest-neighbour entanglement reappears as the array grows further. In the large-array limit, both pump strengths sustain entanglement throughout the cycle, but the weaker pump gives the larger minimum.
\end{abstract}
\maketitle
\setlength{\abovedisplayskip}{7pt plus 2pt minus 3pt}
\setlength{\belowdisplayskip}{7pt plus 2pt minus 3pt}
\setlength{\abovedisplayshortskip}{3pt plus 2pt minus 1pt}
\setlength{\belowdisplayshortskip}{5pt plus 2pt minus 2pt}
\section{Introduction}\label{sec:introduction}
Radiation pressure couples a cavity field to mechanical motion, allowing light or microwaves to probe and control the quantum state of a
resonator~\cite{R01,R02,R04}. Advances in this field include ground-state cooling~\cite{R06,R07,R09,R10}, control of individual mechanical
excitations~\cite{R11}, coherent coupling between cavity and mechanical modes~\cite{R12,R13}, and the observation of radiation pressure shot
noise~\cite{R18}. Early proposals explored how to entangle two mechanical oscillators~\cite{R19} or a mechanical oscillator and an electromagnetic
field~\cite{R20,R21}. Experiments have since demonstrated both forms of entanglement~\cite{R23,R24,R25} and enabled direct measurements of
correlations between resonators~\cite{R26,R28,Wollack2022}. For a pair embedded in an array, a further question is how the other resonators
influence these correlations.

Squeezing offers one route to mechanical entanglement. A mechanical mode is squeezed when fluctuations in one component of its motion, called a
quadrature, fall below the ground-state level. Agarwal and Huang showed how an intracavity parametric amplifier can transfer optical squeezing to
mechanical motion~\cite{R29}. Several experiments have demonstrated mechanical squeezing~\cite{R30,R31,R32,R33}. Engineered reservoirs can also
generate squeezing~\cite{R34} and stabilize mechanical entanglement~\cite{R35,R36,R38,R40}. Photon hopping can entangle mechanical
resonators in separate cavities~\cite{R22} and generate intercavity photon--phonon entanglement~\cite{R48}. Hu \emph{et al.} showed that parametric amplifiers in two equally driven,
photon-coupled cavities can enhance entanglement between their mirrors~\cite{R41}. Related schemes use parametric amplification to squeeze
a collective mechanical mode~\cite{Hu2020} or enhance entanglement in cascaded cavities~\cite{Zhou2025}. Mixing suitably squeezed modes can
generate entanglement~\cite{Wolf2003,R53}, but the outcome for a given pair depends on its shared correlations and local noise~\cite{R57,R58}.

The motion of each resonator in an array can be expressed as a superposition of collective modes, each with a distinct spatial pattern~\cite{R43,R44}.
They can mediate long-range interactions~\cite{R45,R46} and provide a means to manipulate mechanical states~\cite{R47} and engineer collective
dissipation~\cite{R49}. Lattice geometry shapes the collective modes~\cite{R50,R52}. In superconducting optomechanical arrays, measurements
of the spatial profiles of microwave modes have allowed the underlying couplings to be reconstructed~\cite{R51}. How the array is driven also influences which resonators
become entangled. Zippilli \emph{et al.} showed that coupling the central oscillator of a chain to a squeezed reservoir can entangle pairs on opposite
sides~\cite{R39}. Hao \emph{et al.} showed how two-tone driving and Coulomb coupling can generate periodic tripartite entanglement among three
mechanical oscillators~\cite{R42}. In an optomechanical crystal, Bemani \emph{et al.} found quantum correlations between mechanical resonators even
when the pairs they examined were separable~\cite{Bemani2019}.

Understanding how mechanical entanglement arises in small optomechanical arrays provides a natural starting point for designing larger systems. However, adding resonators changes the collective modes of the array and, consequently, how mechanical fluctuations combine at individual sites. This raises two questions. To what extent can strategies for generating mechanical entanglement in small arrays be extended to larger ones? If entanglement between neighbours disappears, can a resonator still be entangled with both neighbours jointly? To address these questions, we consider a ring of identical optomechanical cavities coupled solely through photon hopping. Each cavity receives the same coherent drive and parametric pump. The coherent drive enhances the coupling between optical and mechanical fluctuations, while the parametric pump generates optical squeezing that can be transferred to mechanical motion~\cite{R29}.

To understand the physical mechanism of entanglement generation, we first consider a three-site array. Photon hopping separates the collective optical resonances, causing them to respond differently to the same pump. Through radiation pressure, these differences are transferred to the collective mechanical modes, which acquire different degrees and orientations of squeezing. We show how the resulting differences in their fluctuations give rise to correlations that can entangle neighbouring resonators. We further demonstrate that pairwise and genuine tripartite entanglement can coexist throughout the pump cycle. The effect of pump strength changes with array size. Of the two pumps considered, the stronger yields a larger minimum entanglement over a cycle in small arrays, whereas the weaker is more effective in larger ones. We explain this reversal by showing how additional collective modes alter the balance between local fluctuations and correlations between neighbours. In six- and seven-site rings at the higher gain, three consecutive resonators exhibit genuine tripartite entanglement within the linearized Gaussian model even though all three reduced pairs are separable. In the large-array limit, both pump strengths sustain nearest-neighbour entanglement throughout the cycle, with the weaker pump yielding the larger minimum. Finally, we show how thermal fluctuations and excess cavity noise limit the persistence of entanglement and how detuning disorder affects individual pairs.

Section~\ref{sec:model} introduces the model and describes how we calculate
entanglement over a pump cycle. Section~\ref{sec:three} explains how entanglement arises in the three-site ring and assesses the rotating-wave
approximation. Section~\ref{sec:results} examines how entanglement depends on ring size, distance between resonators, temperature, detuning disorder,
and excess cavity noise. Appendix~\ref{app:numerics} describes the stability analysis and numerical checks. Appendix~\ref{app:tripartite} examines how
three consecutive resonators share entanglement in rings of different sizes.

\section{Physical model and periodic dynamics}
\label{sec:model}

In this section, we develop the theoretical framework for
investigating mechanical entanglement in uniformly driven
optomechanical arrays. Starting from the master equation, we
determine the classical motion of the array and derive the
equations governing quantum fluctuations about this motion.
The periodic nature of the parametric drive requires us to
follow these fluctuations throughout a pump cycle. We then
use the resulting covariance matrix to detect and quantify
entanglement between mechanical resonators at each pump phase.

\subsection{Uniformly driven optomechanical ring}
\label{sec:ring}

\begin{figure}[t]
\centering
\includegraphics[width=.94\columnwidth]{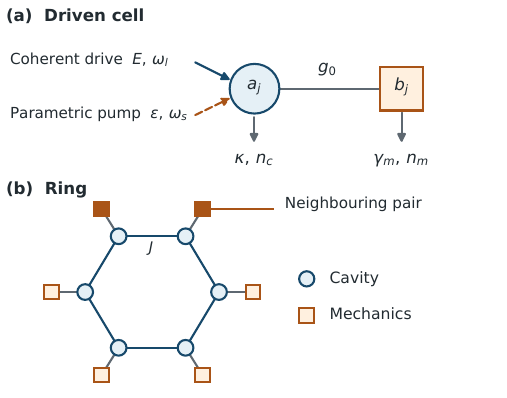}
\caption{Uniformly driven optomechanical ring. (a) Each cell consists
of a cavity mode $a_j$ coupled to a mechanical mode $b_j$ through
radiation pressure with single-photon coupling strength $g_0$.
A coherent drive $(E,\omega_l)$ and a parametric pump
$(\epsilon,\omega_s)$ act on the cavity. The downward arrows indicate
coupling to independent reservoirs with energy decay rates $\kappa$
and $\gamma_m$ and mean thermal occupations $n_c$ and $n_m$,
respectively. (b) A six-site ring illustrating the array geometry.
Photons hop between neighbouring cavities at a rate $J$, while each
mechanical resonator interacts only with its local cavity. Filled
squares identify a neighbouring mechanical pair whose entanglement
is investigated. The drives and reservoirs are omitted from panel~(b)
for clarity.}
\label{fig:model}
\end{figure}

We consider a ring of $N\geq3$ optomechanical cells, each
consisting of a cavity and a mechanical resonator
(Fig.~\ref{fig:model}). At site $j$, the operators $a_j$
and $b_j$ annihilate a cavity photon of frequency $\omega_{c,j}$
and a mechanical phonon of frequency $\omega_m$, respectively.
Within each cell, radiation pressure couples the photon number
to the displacement of the mechanical resonator with a
single-photon coupling strength $g_0$~\cite{R01}
[Fig.~\ref{fig:model}(a)]. Unless otherwise stated, all cavities
have the same resonance frequency, $\omega_{c,j}=\omega_c$.
Photons hop between neighbouring cavities at a rate $J$, with
site $N+1$ identified with site $1$ [Fig.~\ref{fig:model}(b)].
Although the mechanical resonators do not interact directly,
photon hopping and radiation pressure allow them to develop
correlations through the cavity fields.

Two drives act on each cavity. A coherent field of complex amplitude
$E$ and frequency $\omega_l$ enhances the coupling between optical and
mechanical fluctuations. To squeeze the cavity field, we use a pump
of frequency $\omega_s$ to drive a degenerate parametric interaction
that creates and annihilates photon pairs in the same cavity mode. The amplitude and phase of each drive are uniform across
the ring. We take the pump phase as our reference and denote the real,
nonnegative parametric gain by $\epsilon$.
Mechanical motion produces sidebands at $\omega_l\pm\omega_m$.
The frequencies of the two photons in a pair sum to $\omega_s$,
so their mean frequency is $\omega_s/2$. Following Agarwal and
Huang~\cite{R29}, we choose $\omega_s=2(\omega_l+\omega_m)$ to place
this mean frequency on the upper sideband. Tuning the driven optical
resonance to this sideband facilitates the transfer of squeezing to
mechanical motion [Eq.~\eqref{eq:operating}].

We transform the cavity fields to a frame rotating at $\omega_l$ and
define the bare detuning as $\Delta_j=\omega_l-\omega_{c,j}$.
The Hamiltonian in this frame is
\begin{align}
\frac{H(t)}{\hbar}
={}&\sum_j\bigl[-\Delta_j a_j^\dagger a_j+\omega_m b_j^\dagger b_j
\nonumber\\[-2pt]
&\quad-g_0 a_j^\dagger a_j(b_j+b_j^\dagger)
+i(Ea_j^\dagger-E^*a_j)\bigr]
\nonumber\\
&-J\sum_{\langle j\ell\rangle}(a_j^\dagger a_\ell+a_\ell^\dagger a_j)
\nonumber\\
&+\frac{i\epsilon}{2}\sum_j
\bigl(e^{-2i\omega_m t}a_j^{\dagger 2}-e^{2i\omega_m t}a_j^2\bigr).
\label{eq:H}
\end{align}
The sum over $\langle j\ell\rangle$ counts each nearest-neighbour
bond once.  For a nonzero pump, $H(t+T_p)=H(t)$ with $T_p=\pi/\omega_m$.
We use \emph{pump cycle} to denote this rotating-frame period, which differs from the laboratory pump period $2\pi/\omega_s$.
To account for dissipation and thermal fluctuations, we couple each cavity and mechanical resonator to independent local
Markovian reservoirs. The density operator $\rho$ of the array then obeys the master equation
\begin{align}
\dot{\rho}={}&-\frac{i}{\hbar}[H(t),\rho]
\nonumber\\
&+\kappa\sum_j\bigl[(n_c+1)\mathcal D[a_j]\rho
+n_c\mathcal D[a_j^\dagger]\rho\bigr]
\nonumber\\
&+\gamma_m\sum_j\bigl[(n_m+1)\mathcal D[b_j]\rho
+n_m\mathcal D[b_j^\dagger]\rho\bigr].
\label{eq:master}
\end{align}
Here, $\mathcal D[o]\rho=o\rho o^\dagger -\{o^\dagger o,\rho\}/2$ denotes the Lindblad dissipator
associated with the jump operator $o$, and $\{\cdot,\cdot\}$ denotes the anticommutator. The cavity and mechanical energy
decay rates are $\kappa$ and $\gamma_m$, respectively. At a common reservoir temperature $T$, the mean thermal
occupations are $n_\mu=[\exp(\hbar\omega_\mu/k_{\mathrm B}T)-1]^{-1}$, where $\mu=c,m$ and $k_{\mathrm B}$ is the Boltzmann constant.

We first use Eq.~\eqref{eq:master} to determine the classical motion of the array, which provides the starting point for describing
its quantum fluctuations.

\subsection{Classical dynamics and operating point}
\label{sec:operating}

To facilitate the transfer of optical squeezing to mechanical motion, we first determine the amplitude and frequency of the coherent drive in the absence of the parametric pump. We then examine how switching on the pump modifies the classical motion of the array. The resulting periodic amplitudes determine the time-dependent optomechanical coupling and effective cavity detuning that govern the quantum fluctuations.

Let $\alpha_j(t)=\langle a_j(t)\rangle$ and $\beta_j(t)=\langle b_j(t)\rangle$ denote the mean optical and
mechanical amplitudes at site $j$. Taking the first moments of Eq.~\eqref{eq:master} and applying the mean-field approximation,
which neglects the feedback of fluctuations on the mean fields, we obtain
\begin{align}
\dot\alpha_j={}&
\bigl[-\kappa/2+i\widetilde\Delta_j(t)\bigr]\alpha_j
+iJ(\alpha_{j-1}+\alpha_{j+1})
\nonumber\\
&+\epsilon e^{-2i\omega_m t}\alpha_j^*+E,
\label{eq:mean_a}\\
\dot\beta_j={}&-(\gamma_m/2+i\omega_m)\beta_j
+ig_0|\alpha_j|^2.
\label{eq:mean_b}
\end{align}
The effective local detuning
$\widetilde{\Delta}_j(t)=\Delta_j+2g_0\operatorname{Re}\beta_j(t)$
includes the shift of the cavity resonance due to the mechanical
displacement.

To determine the appropriate coherent drive frequency, we first
identify the optical mode excited by the uniform drive. For
identical cavities, the uniform coherent drive couples only to
the symmetric optical mode $a_s=N^{-1/2}\sum_j a_j$. This follows
by writing the drive term in Eq.~\eqref{eq:H} as
$i\hbar\sqrt{N}(Ea_s^\dagger-E^*a_s)$. We consider the uniform
solution $\alpha_j(t)=\alpha(t)$ and $\beta_j(t)=\beta(t)$, for
which $\langle a_s\rangle=\sqrt{N}\alpha$. The two neighbours of
each cavity contribute $2iJ\alpha$ to Eq.~\eqref{eq:mean_a}.
Hopping thus lowers the symmetric-mode frequency by $2J$. With
$\Delta=\omega_l-\omega_c$, the corresponding detuning given in Eq.~\eqref{eq:mean_a} becomes
\[
\Delta_s(t)=\widetilde{\Delta}(t)+2J
=\Delta+2g_0\operatorname{Re}\beta(t)+2J.
\]
To determine the coherent drive amplitude and frequency, we first
establish a stationary reference operating point with the
parametric pump switched off ($\epsilon=0$). Let $\alpha_*$ and
$\beta_*$ denote the stationary amplitudes at each site. We choose
the coherent-drive phase relative to the pump so that the enhanced
optomechanical coupling $G_*=g_0\alpha_*$ is real and positive.
Setting $\dot\beta=0$ in Eq.~\eqref{eq:mean_b} gives
$\beta_*=g_0|\alpha_*|^2/(\omega_m-i\gamma_m/2)$.

To facilitate the transfer of optical squeezing to mechanical
motion, we tune the coherent drive one mechanical frequency below
the symmetric-mode resonance. A drive photon can then absorb a
phonon and scatter resonantly into this mode, favouring excitation
exchange between optical and mechanical fluctuations. This
red-sideband condition reads
\[
\Delta_{s,*}=\Delta+2g_0\operatorname{Re}\beta_*+2J=-\omega_m.
\]
The stationary optical equation~\eqref{eq:mean_a} gives
$E=(\kappa/2-i\Delta_{s,*})\alpha_*$. Substituting $\alpha_*=G_*/g_0$
into this relation and using $\beta_*$ in the red-sideband condition,
we obtain
\begin{align}
E&=\frac{G_*}{g_0}(\kappa/2+i\omega_m),
\nonumber\\
\Delta&=-\omega_m-2J-
\frac{2G_*^2\omega_m}{\omega_m^2+(\gamma_m/2)^2}.
\label{eq:operating}
\end{align}
The two corrections to $-\omega_m$ compensate for photon hopping
and the static mechanical displacement, respectively. The upper
sideband $\omega_l+\omega_m$ now coincides with the symmetric-mode
resonance at the reference operating point.
Table~\ref{tab:parameters} lists the parameters used below.

Having established the reference operating point, we switch on
the parametric pump at $\omega_s=2(\omega_l+\omega_m)$, keeping
$E$ and $\Delta$ fixed at the values determined by
Eq.~\eqref{eq:operating}. The pump modulates the intracavity field
and, through radiation pressure, the mechanical displacement.
We seek the periodic solution of Eqs.~\eqref{eq:mean_a}
and~\eqref{eq:mean_b} that connects continuously to the stationary
solution as $\epsilon$ tends to zero. The boundary conditions are
$\alpha(T_p)=\alpha(0)$ and $\beta(T_p)=\beta(0)$.

To see how the operating point affects the dynamics, we combine the local detuning and hopping terms in Eq.~\eqref{eq:mean_a}.
For the uniform solution, the optical equation becomes
\begin{equation}
    \dot\alpha=\bigl[-\kappa/2+i\Delta_s(t)\bigr]\alpha
+\epsilon e^{-2i\omega_m t}\alpha^*+E.
\label{eq:alphadot}
\end{equation}
Substituting the bare detuning from Eq.~\eqref{eq:operating} into $\Delta_s(t)$ gives
\begin{equation}
\Delta_s(t)=-\omega_m+
2g_0\operatorname{Re}\bigl[\beta(t)-\beta_*\bigr].
\label{eq:Delta_s}
\end{equation}
Thus, any departure from the red sideband during a pump cycle is set by the change in mechanical displacement from its unpumped value.

\begin{table}[b]
\caption{Reference parameters. The upper block uses device parameters
from Teufel \emph{et al.}~\cite{R13}. We estimate $g_0$ by multiplying
the magnitude of the cavity frequency shift per unit displacement
by the mechanical zero-point displacement. The lower block lists
the operating parameters chosen for the ring. Here the modes we
call optical have microwave frequencies.}
\label{tab:parameters}
\centering
\begin{tabular}{@{}ll@{}}
\toprule
Quantity & Value \\
\midrule
Cavity frequency $\omega_c/(2\pi)$ & $7.47\,\mathrm{GHz}$\\
Mechanical frequency $\omega_m/(2\pi)$ & $10.69\,\mathrm{MHz}$\\
Single-photon coupling $g_0/(2\pi)$ & $230\,\mathrm{Hz}$\\
Cavity linewidth $\kappa/(2\pi)$ & $170\,\mathrm{kHz}$\\
Mechanical linewidth $\gamma_m/(2\pi)$ & $30\,\mathrm{Hz}$\\
\midrule
Reference enhanced coupling $G_*/\omega_m$ & $0.04$\\
Photon hopping $J/\omega_m$ & $0.01$\\
Parametric gain $\epsilon/\omega_m$ & $0.004$, $0.006$\\
Reference bath temperature $T$ & $40\,\mathrm{mK}$\\
\bottomrule
\end{tabular}
\end{table}

The cancellation of $J$ from Eq.~\eqref{eq:Delta_s} allows us to vary the
hopping rate while keeping the uniform classical motion fixed.
For each $J$, we adjust $\Delta$ according to Eq.~\eqref{eq:operating}
and maintain $\omega_s/2=\omega_l+\omega_m$. Neither the optical
equation~\eqref{eq:alphadot} nor the mechanical equation~\eqref{eq:mean_b}
depends on $N$. Increasing the ring size therefore leaves the
field at each site unchanged, even though the amplitude of the
symmetric mode grows as $\sqrt{N}$. At fixed $G_*$ and $\epsilon$,
these properties allow us to compare rings of different sizes
and hopping rates on the same classical trajectory, provided it
remains stable. Changes in mechanical entanglement can then be
traced to the collective fluctuations. When the cavity frequencies vary across the ring, we solve for
the periodic amplitudes at each site as described in
Appendix~\ref{app:periodic}. In either case, these amplitudes
determine the coefficients of the fluctuation equations derived
below.

\subsection{Linearized quantum dynamics and periodic covariance}
\label{sec:fluctuations}

To determine the correlations between mechanical resonators, we consider quantum fluctuations about the periodic classical
motion obtained from Eqs.~\eqref{eq:mean_a} and~\eqref{eq:mean_b}. We write $a_j=\alpha_j(t)+d_j$ and $b_j=\beta_j(t)+c_j$,
where $d_j$ and $c_j$ are the optical and mechanical fluctuation operators, respectively. Substituting these expressions into the equations of motion
derived from Eqs.~\eqref{eq:H} and~\eqref{eq:master} and using Eqs.~\eqref{eq:mean_a} and~\eqref{eq:mean_b} eliminates the
classical contributions. When the optical fluctuations are small compared with the coherent amplitude, we neglect the
cubic interaction $-\hbar g_0d_j^\dagger d_j(c_j+c_j^\dagger)$. We examine the validity of this approximation in
Appendix~\ref{app:checks}. Defining the enhanced optomechanical coupling $G_j(t)=g_0\alpha_j(t)$, we obtain the quadratic Hamiltonian
\begin{align}
\frac{H^{(2)}(t)}{\hbar}
={}&\sum_j\Bigl[-\widetilde{\Delta}_j(t)d_j^\dagger d_j
+\omega_m c_j^\dagger c_j\nonumber\\
&\quad-\bigl(G_j^*(t)d_j+G_j(t)d_j^\dagger\bigr)
(c_j+c_j^\dagger)\Bigr]\nonumber\\
&-J\sum_{\langle j\ell\rangle}
\bigl(d_j^\dagger d_\ell+d_\ell^\dagger d_j\bigr)\nonumber\\
&+\frac{i\epsilon}{2}\sum_j
\bigl(e^{-2i\omega_m t}d_j^{\dagger 2}
-e^{2i\omega_m t}d_j^2\bigr).
\label{eq:linearized_interaction}
\end{align}
Equation~\eqref{eq:linearized_interaction} retains both the excitation-exchange and counter-rotating terms of the optomechanical interaction.

Under the quadratic Hamiltonian and the linear reservoir coupling operators in Eq.~\eqref{eq:master}, an initially Gaussian state
remains Gaussian. Its first and second moments then fully specify the state~\cite{R53}. Local displacements can
remove the first moments without changing the entanglement. The covariance matrix therefore suffices to determine the
entanglement of the asymptotic Gaussian state. For the optical mode at site $j$, we define the quadratures
\mbox{$X_j=(d_j+d_j^\dagger)/\sqrt{2}$} and \mbox{$Y_j=(d_j-d_j^\dagger)/(i\sqrt{2})$}. Replacing $d_j$ by $c_j$ in
these expressions gives the mechanical quadratures $q_j$ and $p_j$, respectively. With this convention, $[X_j,Y_j]=[q_j,p_j]=i$ and
each vacuum quadrature has variance $1/2$. We order the quadratures by site in the vector $R=(X_1,Y_1,q_1,p_1,\ldots,X_N,Y_N,q_N,p_N)^T$.
Writing $\delta R=R-\langle R\rangle$, we define the elements of the $4N\times4N$ covariance matrix as $V_{uv}=\langle\{\delta R_u,\delta R_v\}\rangle/2$.
The diagonal entries give the individual variances, and the off-diagonal entries describe correlations between quadratures.

Combining Eq.~\eqref{eq:linearized_interaction} with the damping and noise from Eq.~\eqref{eq:master} gives the quantum Langevin
equations $\dot R=A(t)R+\xi(t)$. The drift matrix $A(t)$ describes the coherent dynamics and damping. Its entries are given in
Appendix~\ref{app:periodic}. The reservoir noise $\xi(t)$ has zero mean, and its symmetrized correlations define the diffusion matrix
$D$ through $\langle\{\xi_u(t),\xi_v(t')\}\rangle/2=D_{uv}\delta(t-t')$. Taking the symmetrized second moments of the Langevin equations
yields the differential Lyapunov equation
\begin{align}
\dot V &= A(t)V+V A^T(t)+D, \label{eq:lyap}\\
D &= \bigoplus_{j=1}^N
\left[\kappa(n_c+\tfrac12)I_2\oplus
\gamma_m(n_m+\tfrac12)I_2\right],\nonumber
\end{align}
where $I_2$ is the two-dimensional identity matrix. The first two terms in Eq.~\eqref{eq:lyap} describe how the coupled dynamics
redistribute existing fluctuations and correlations. The independent reservoirs inject thermal and vacuum noise locally, giving $D$ its
block-diagonal form. At the unpumped operating point, $A$ is constant. If the motion is stable, we can find the stationary covariance by setting $\dot V=0$
in Eq.~\eqref{eq:lyap}. Once we turn on the pump, both the parametric interaction and the periodic mean fields contribute to a drift
matrix that satisfies \mbox{$A(t+T_p)=A(t)$}. The covariance can then vary within a cycle even after transients have decayed. We therefore seek a
solution that repeats at the same phase of each cycle, $V(t+T_p)=V(t)$~\cite{Pietikainen2020}.

To follow a fluctuation from time $s$ to time $t$ in the absence
of further noise, we introduce the propagator $\Phi(t,s)$ defined
by $\partial_t\Phi(t,s)=A(t)\Phi(t,s)$ and $\Phi(s,s)=I_{4N}$.
Over one cycle, a perturbation evolves under $P=\Phi(T_p,0)$.
The eigenvalues of $P$ are the Floquet multipliers. If all have
modulus less than unity, perturbations decay over successive cycles
and the covariance approaches a unique periodic solution for the
chosen classical trajectory.
To find this solution, we first propagate an arbitrary initial
covariance $V(0)$. Integrating Eq.~\eqref{eq:lyap} gives
\[
\begin{aligned}
V(t)={}&\Phi(t,0)V(0)\Phi^T(t,0)\\
&+\int_0^t\Phi(t,s)D\Phi^T(t,s)\,\mathrm{d}s.
\end{aligned}
\]
The first term propagates the initial covariance to time $t$.
The integral accumulates the noise injected at each time $s$ and
propagated from $s$ to $t$. Evaluating this solution at $t=T_p$
and imposing the periodic boundary condition $V(T_p)=V(0)$ gives
the discrete Lyapunov equation~\cite{Varga2013}
\begin{align}
V(0)&=P V(0)P^T+Q,\label{eq:discrete}\\
Q&=\int_0^{T_p}\Phi(T_p,s)D\Phi^T(T_p,s)\,\mathrm{d}s.\nonumber
\end{align}
The propagated covariance $PV(0)P^T$ and the noise contribution $Q$
accumulated over the cycle must together reproduce $V(0)$.
We solve Eq.~\eqref{eq:discrete} for this initial covariance and
substitute it into
the general solution of Eq.~\eqref{eq:lyap} to recover the asymptotic
covariance $V(t)$ at every phase of the cycle.

In a uniform ring, the same optomechanical coupling acts at every
site. We diagonalize the photon-hopping matrix with a real orthogonal
transformation and apply it to both the optical and mechanical modes.
Each collective optical mode then couples to just one mechanical mode
with the same spatial profile. Since the reservoirs are independent
and have identical noise statistics across sites, the transformation
also leaves $D$ unchanged. We can therefore solve Eq.~\eqref{eq:discrete}
for each collective mode pair separately and transform the resulting
covariances back to the site basis. When the cavity frequencies vary
across the ring, we instead solve for the full covariance in the site
basis. Appendix~\ref{app:numerics} gives the numerical procedure
and consistency checks. In both cases, the site covariance provides
the mechanical correlations needed to evaluate pairwise entanglement.

\subsection{Mechanical entanglement}\label{sec:entanglement}

To isolate the mechanical pair at sites $j$ and $\ell$, we trace
out the cavities and all other resonators. The covariance matrix of
the resulting two-mode Gaussian state is the $4\times4$ submatrix
of $V(t)$ obtained by retaining the rows and columns associated
with $(q_j,p_j,q_\ell,p_\ell)$.
In this order, it takes the form
\[
V_{j\ell}(t)=
\begin{pmatrix}
L_j(t)&C_{j\ell}(t)\\
C_{j\ell}^{T}(t)&L_\ell(t)
\end{pmatrix},
\]
where the $2\times2$ blocks $L_j$ and $L_\ell$ describe the local
fluctuations and $C_{j\ell}$ contains the correlations between the
resonators. Even a separable pair can have a nonzero $C_{j\ell}$.
The entanglement test must therefore account for both the shared
correlations and the local fluctuations.
For a two-mode Gaussian state, the positive partial transpose
criterion provides a necessary and sufficient test of
separability~\cite{R54}. Partial transposition with respect to
resonator $\ell$ reverses the sign of $p_\ell$ and leaves the other
three quadratures unchanged. The transformed covariance is
\mbox{$\widetilde V_{j\ell}=\Lambda V_{j\ell}\Lambda$}, where
\mbox{$\Lambda=\operatorname{diag}(1,1,1,-1)$}.

The pair is separable if and only if $\widetilde V_{j\ell}$
satisfies the quantum uncertainty relation. To express this
condition, we introduce the symplectic form
$\Omega_2=\Omega_1\oplus\Omega_1$, where
$\Omega_1=\left(\begin{smallmatrix}0&1\\-1&0\end{smallmatrix}\right)$.
With the quadrature normalization of Sec.~\ref{sec:fluctuations},
the uncertainty relation requires the matrix
$\widetilde V_{j\ell}+i\Omega_2/2$ to be positive semidefinite.
The eigenvalues of $i\Omega_2\widetilde V_{j\ell}$ occur in pairs
$\pm\widetilde\nu_-$ and $\pm\widetilde\nu_+$, where
$\widetilde\nu_-\leq\widetilde\nu_+$ are the two positive symplectic
eigenvalues of $\widetilde V_{j\ell}$. The uncertainty relation
requires both to be at least $1/2$. Thus, the resonators are
entangled precisely when $\widetilde\nu_-<1/2$.
The smaller symplectic eigenvalue also determines the logarithmic
negativity~\cite{R57,R56},
\begin{equation}
E_N(t)=\max\!\left\{0,-\ln\!\left[2\widetilde\nu_-(t)\right]\right\},
\label{eq:EN}
\end{equation}
where $\ln$ denotes the natural logarithm. The subscript in
$E_N$ denotes negativity, and $N$ on its own denotes the number
of sites. The logarithmic
negativity vanishes for a separable pair and increases as
$\widetilde\nu_-(t)$ decreases below $1/2$.

The pair can be entangled at one pump phase and separable at
another. To distinguish peak entanglement from entanglement
sustained throughout the cycle, we consider both extrema,
\[
\begin{aligned}
E_N^{\min}&=\min_{0\leq t\leq T_p}E_N(t),\\
E_N^{\max}&=\max_{0\leq t\leq T_p}E_N(t).
\end{aligned}
\]
Entanglement persists throughout the cycle if $E_N^{\min}>0$.
If $E_N^{\min}=0$, the maximum distinguishes two cases.
When $E_N^{\max}>0$, the pair is entangled at some pump phases
and separable at others. When $E_N^{\max}=0$, it remains
separable throughout the cycle.
We estimate these extrema at uniformly spaced pump phases
and check convergence by refining the phase grid
(Appendix~\ref{app:checks}). Throughout, numerical statements
about persistence over a cycle refer to these sampled phases.

We next use the three-site ring to identify how photon hopping
changes the local fluctuations and the correlations between
neighbouring resonators.

\section{Entanglement generation in a three-site ring}
\label{sec:three}

The three-site ring has only two distinct collective optical
resonances. This simple spectrum allows us to trace the origin of
mechanical entanglement to differences in the way the collective
modes respond to the same pump. We then examine how accurately
the rotating-wave approximation describes this entanglement as
the pump strength increases.

\subsection{From collective-mode squeezing to mechanical entanglement}
\label{sec:collective_squeezing}

In the absence of photon hopping, the three optomechanical cells
evolve independently. The pump can squeeze the motion of each
resonator, yet the resonators remain uncorrelated in the
asymptotic state. To understand how photon hopping enables mechanical entanglement,
we express the linearized Hamiltonian in Eq.~\eqref{eq:linearized_interaction}
in terms of collective optical and mechanical modes.
In a three-site ring, each cavity exchanges photons with both of the others.
Writing $\boldsymbol d=(d_1,d_2,d_3)^T$, we express the hopping term
in Eq.~\eqref{eq:linearized_interaction} as
\begin{equation}
\frac{H_{\mathrm{hop}}}{\hbar}
=-J\boldsymbol d^\dagger
\begin{pmatrix}
0&1&1\\
1&0&1\\
1&1&0
\end{pmatrix}
\boldsymbol d.
\label{eq:hopping_matrix}
\end{equation}
The matrix has a symmetric eigenvector
\[
\boldsymbol u_s=(1,1,1)^T/\sqrt{3}
\]
with eigenvalue $2$.
For any vector $\boldsymbol u$ orthogonal to $\boldsymbol u_s$,
the components sum to zero, so the matrix maps $\boldsymbol u$
to $-\boldsymbol u$. The two remaining modes therefore share the
eigenvalue $-1$. We label these degenerate modes $\mathrm d_1$ and $\mathrm d_2$ and use the subscript $d$ for quantities common to both.
\begin{figure*}[t]
\centering
\includegraphics[width=.96\textwidth]{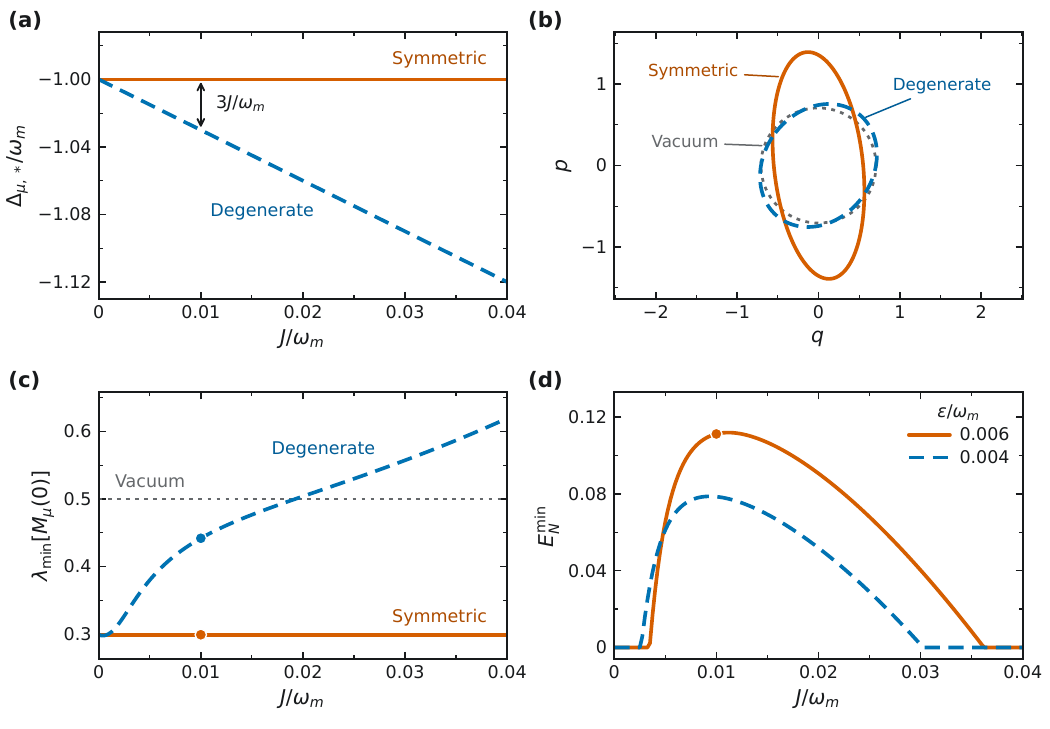}
\caption{Collective squeezing and mechanical pair entanglement in a three-site ring.
(a) Optical detunings with the pump off. Adjusting the bare detuning
according to Eq.~\eqref{eq:operating} keeps the symmetric mode ($s$)
on the red sideband as its separation from the degenerate modes ($d$)
increases.
(b) Collective mechanical covariance ellipses at $J/\omega_m=0.01$.
The semiaxes are the principal quadrature standard deviations.
The dotted circle has the vacuum radius $1/\sqrt{2}$.
(c) Smallest eigenvalue of each collective mechanical covariance matrix.
The dotted line marks the vacuum variance $1/2$.
Panels (b) and (c) refer to $t=0$ and $\epsilon/\omega_m=0.006$.
(d) Minimum pairwise logarithmic negativity over 129 uniformly
spaced times in one pump cycle at each indicated gain.
The dots in (c) and (d) mark the parameters of (b).
We use $G_*/\omega_m=0.04$, $T=40$~mK, and the remaining
parameters in Table~\ref{tab:parameters}.}
\label{fig:triangle}
\end{figure*}

We now use these eigenvectors to express the optical and mechanical
fluctuations in the collective-mode basis. Let $U$ be the real orthogonal
matrix whose columns are the orthonormal eigenvectors of the hopping
matrix in Eq.~\eqref{eq:hopping_matrix}. We use the same spatial profiles
for both sets of fluctuations,
\[
d_j=\sum_\mu U_{j\mu}d_\mu,\qquad
c_j=\sum_\mu U_{j\mu}c_\mu,
\]
where $\mu\in\{s,\mathrm d_1,\mathrm d_2\}$ labels the collective
modes. For the uniform classical solution, the local detuning
$\widetilde{\Delta}(t)$ and the enhanced optomechanical coupling
$G(t)=g_0\alpha(t)$ are identical at all sites. Since $\sum_j U_{j\mu}\,U_{j\nu}=\delta_{\mu\nu}$, the
pair-creation term satisfies
$\sum_j d_j^{\dagger 2}=\sum_\mu d_\mu^{\dagger 2}$.
The same orthogonality ensures that each optical mode couples only to
the mechanical mode with the same spatial profile. Substituting these
transformations into Eq.~\eqref{eq:linearized_interaction}, we obtain
\begin{equation}
\begin{aligned}
\frac{H^{(2)}(t)}{\hbar}
=\sum_\mu\Bigl[
&-\Delta_\mu(t)d_\mu^\dagger d_\mu
+\omega_m c_\mu^\dagger c_\mu\\
&-\bigl(G^*(t)d_\mu+G(t)d_\mu^\dagger\bigr)
(c_\mu+c_\mu^\dagger)\\
&+\frac{i\epsilon}{2}\bigl(e^{-2i\omega_m t}d_\mu^{\dagger 2}
-e^{2i\omega_m t}d_\mu^2\bigr)\Bigr].
\end{aligned}
\label{eq:collective_hamiltonian}
\end{equation}

Here, $\Delta_\mu(t)$ is the effective detuning of collective optical
mode $\mu$. Combining the local optical and hopping terms in
Eq.~\eqref{eq:linearized_interaction} gives
$\Delta_\mu(t)=\widetilde{\Delta}(t)+J\lambda_\mu$, where $\lambda_\mu$
is the corresponding eigenvalue of the matrix in Eq.~\eqref{eq:hopping_matrix}.
Using the eigenvalues $2$ and $-1$, we obtain
\begin{equation}
\begin{aligned}
\Delta_s(t)&=\widetilde{\Delta}(t)+2J,\\
\Delta_d(t)&=\widetilde{\Delta}(t)-J.
\end{aligned}
\label{eq:triangle_detunings}
\end{equation}
Figure~\ref{fig:triangle}(a) illustrates the resulting splitting of the
optical resonances. At the unpumped operating point in Eq.~\eqref{eq:operating},
$\Delta_{s,*}=-\omega_m$ and $\Delta_{d,*}=-\omega_m-3J$. Switching on
the pump shifts both resonances equally through the mechanical displacement,
so their separation remains $3J$ throughout the cycle. As we vary $J$,
adjusting the bare detuning according to Eq.~\eqref{eq:operating} keeps
the symmetric-mode detuning in Eq.~\eqref{eq:Delta_s} unchanged.
The degenerate resonance therefore moves farther from the upper
mechanical sideband as $J$ increases.
The importance of this splitting becomes apparent from
Eq.~\eqref{eq:collective_hamiltonian}, which separates the array into
three independent optomechanical systems. Although the coherent drive
directly excites only the symmetric optical mode, the parametric pump
acts on all three optical modes with equal gain. Their different detunings lead to different
responses to the pump. Through radiation pressure, these
differences affect both the strength and the orientation of
squeezing in the corresponding mechanical modes.

The reservoir noises remain uncorrelated in this basis
because they are independent and have identical statistics across sites.
We therefore use Eqs.~\eqref{eq:lyap} and~\eqref{eq:discrete} to calculate
the periodic covariance of each optomechanical system separately. Let $M_s(t)$
denote the $2\times2$ quadrature covariance matrix of the
symmetric mechanical mode. The two degenerate modes have identical
drift and diffusion matrices and hence share the same asymptotic
mechanical covariance $M_d(t)$. The eigenvalues of each mechanical
covariance matrix give the minimum and maximum quadrature
variances, and its eigenvectors give the corresponding directions.
Figure~\ref{fig:triangle}(b) shows the mechanical covariance
ellipses at $t=0$ for $J/\omega_m=0.01$ and
$\epsilon/\omega_m=0.006$. The minimum variances of the symmetric
and degenerate modes are $0.30$ and $0.44$, respectively, both
below the vacuum variance of $1/2$. The squeezed quadratures
differ in orientation by about $43^\circ$. Mixing modes squeezed
along different directions can generate entanglement~\cite{Wolf2003}.
In the ring, each resonator participates in several collective modes.
To determine whether their combined fluctuations entangle individual
resonators, we return to the site basis.

Let $\boldsymbol r_\mu=(q_\mu,p_\mu)^T$ denote the quadrature vector
of collective mechanical mode $\mu$. At site $j$, the corresponding
quadrature vector is
\[
\boldsymbol r_j=(q_j,p_j)^T=\sum_\mu U_{j\mu}\boldsymbol r_\mu.
\]
Since distinct collective modes are uncorrelated in the asymptotic
periodic state, only terms with the same mode index contribute to
the covariance. Suppressing the time argument, we obtain
\[
\begin{aligned}
\operatorname{Cov}(\boldsymbol r_j,\boldsymbol r_\ell)
&=U_{js}U_{\ell s}M_s
+\sum_{\mu=\mathrm d_1,\mathrm d_2}U_{j\mu}U_{\ell\mu}M_d\\
&=\frac{1}{3}M_s+
\left(\delta_{j\ell}-\frac{1}{3}\right)M_d.
\end{aligned}
\]
In the second line, we used $U_{js}=1/\sqrt{3}$ and
$\sum_\mu U_{j\mu}U_{\ell\mu}=\delta_{j\ell}$. Setting $j=\ell$
gives the local covariance $L$, while $j\ne\ell$ gives the
cross-covariance $C$. All three pairs therefore have the same
reduced covariance matrix,
\begin{equation}
\begin{aligned}
V_{j\ell}&=\begin{pmatrix}L&C\\C&L\end{pmatrix},\\[3pt]
L&=\frac{M_s+2M_d}{3},\qquad C=\frac{M_s-M_d}{3}.
\end{aligned}
\label{eq:triangle_pair}
\end{equation}
Equation~\eqref{eq:triangle_pair} shows how identical driving can
give rise to correlations between neighbouring resonators. The local fluctuations depend on a weighted
average of the collective covariances, while the correlations between
resonators depend on their difference. Without photon hopping, $M_s=M_d$
and $C=0$. Photon hopping allows the collective covariances to differ, but a nonzero $C$ alone does not establish entanglement.

To understand how these collective fluctuations enter the entanglement
test, we consider the normalized sum and difference of the mechanical
quadratures,
\[
\boldsymbol r_\pm=(q_\pm,p_\pm)^T
=\frac{\boldsymbol r_j\pm\boldsymbol r_\ell}{\sqrt{2}}.
\]
The symmetric mode moves both resonators equally, so its
contributions add in the sum and cancel in the difference.
Using Eq.~\eqref{eq:triangle_pair}, we obtain the respective covariances
\[
L+C=\frac{2M_s+M_d}{3},\qquad L-C=M_d.
\]
Partial transposition reverses the sign of $p_\ell$, exchanging
$p_+$ and $p_-$ while leaving $q_+$ and $q_-$ unchanged. The
uncertainty test thus pairs the position of the sum mode with the
momentum of the difference mode, and vice versa.
For example, at $J/\omega_m=0.01$ with the pump switched off, $C\ne0$,
yet the smallest symplectic eigenvalue after partial transposition is
$\widetilde{\nu}_-\simeq0.52$. The pair is therefore separable. At the
same hopping rate with $\epsilon/\omega_m=0.006$, substituting the
collective covariances in Fig.~\ref{fig:triangle}(b) into
Eq.~\eqref{eq:triangle_pair} and applying partial transposition gives
$\widetilde{\nu}_-(0)\simeq0.45$, below the separability threshold of
$1/2$. To determine whether this entanglement persists throughout the
pump cycle, we evaluate Eq.~\eqref{eq:EN} at each sampled phase. We obtain
$E_N^{\min}\simeq0.11$, confirming that all three pairs remain entangled
at every sampled phase.

We next examine how the collective squeezing changes as the hopping rate
increases. Figure~\ref{fig:triangle}(c) shows the minimum quadrature
variance of each collective mechanical mode at $t=0$. The symmetric mode
retains the same minimum variance because its optical detuning remains
unchanged. For the degenerate modes, the minimum variance initially
decreases slightly and then rises as their optical resonance moves
farther from the upper mechanical sideband.

Figure~\ref{fig:triangle}(d) shows how these changes in collective
fluctuations affect the entanglement between neighbouring resonators.
Here, the minimum is taken over pump phases, whereas the minimum in
Fig.~\ref{fig:triangle}(c) is taken over quadrature directions at a fixed
phase. At intermediate hopping rates, the correlations between neighbours
sustain entanglement throughout the cycle. At larger $J$, the increase
in the minimum variance of the degenerate modes becomes particularly
important because these modes contribute twice the weight of the symmetric
mode to the local covariance $L$ in Eq.~\eqref{eq:triangle_pair}.
Eventually, $E_N^{\min}$ returns to zero. Both pump strengths sustain
entanglement over a finite range of hopping rates. The stronger pump
yields a larger peak value of $E_N^{\min}$ and sustains entanglement
up to larger hopping rates.

Must all three collective mechanical modes be squeezed for two resonators
to become entangled? To answer this question, we follow both squeezing
and entanglement over the full pump cycle at $\epsilon/\omega_m=0.006$.
At $J/\omega_m=0.003$, all three modes are squeezed at every
sampled phase, yet every pair is separable. At $J/\omega_m=0.020$,
neither degenerate mode is squeezed at any sampled phase, yet
$E_N^{\min}\simeq0.09$. Simultaneous squeezing of all three
modes is therefore neither necessary nor sufficient for pairwise
entanglement. The full covariance matrices in Eq.~\eqref{eq:triangle_pair} account for
both the magnitudes and the relative orientations of the collective fluctuations.

The same collective fluctuations also determine how entanglement is
shared among all three resonators. The blocks $L$ and $C$ in
Eq.~\eqref{eq:triangle_pair} specify their joint mechanical covariance
matrix. At the higher reference gain and the reference hopping rate,
the witness in Eq.~\eqref{eq:trip_witness} certifies genuine tripartite
entanglement at every sampled phase [Fig.~\ref{fig:tripartite}(b)].
Pairwise and genuine tripartite entanglement thus coexist in the three-site ring.
The enhancement of pairwise entanglement observed at the higher pump
strength raises a further question. At a fixed hopping rate, does
increasing the pump strength continue to enhance the minimum entanglement
as the system approaches instability?

\subsection{Full periodic dynamics and the rotating-wave approximation}
\label{sec:gain_stability}

Increasing the pump strength can enhance mechanical entanglement at some phases of the pump cycle while suppressing it at others.
To understand how this phase dependence develops as the system approaches instability, we examine two contributions to the
dynamics in Eq.~\eqref{eq:collective_hamiltonian}, namely the counter-rotating terms of the optomechanical interaction and
the periodic modulation of the mean fields.

To separate these effects, we compare three models using the drive settings in Eq.~\eqref{eq:operating} and the remaining
parameters in Table~\ref{tab:parameters}. The full periodic model retains $G(t)$ and $\Delta_\mu(t)$ in
Eq.~\eqref{eq:collective_hamiltonian}. In the fixed-coefficient model, we suppress the modulation of the mean fields by replacing
these quantities with their unpumped values $G_*$ and $\Delta_{\mu,*}$. The explicit parametric drive still makes the
dynamics periodic. In the third model, we apply the rotating-wave approximation (RWA) to this fixed-coefficient model to isolate the effect of the
counter-rotating terms.

\begin{figure*}[t]
\centering
\includegraphics[width=.96\textwidth]{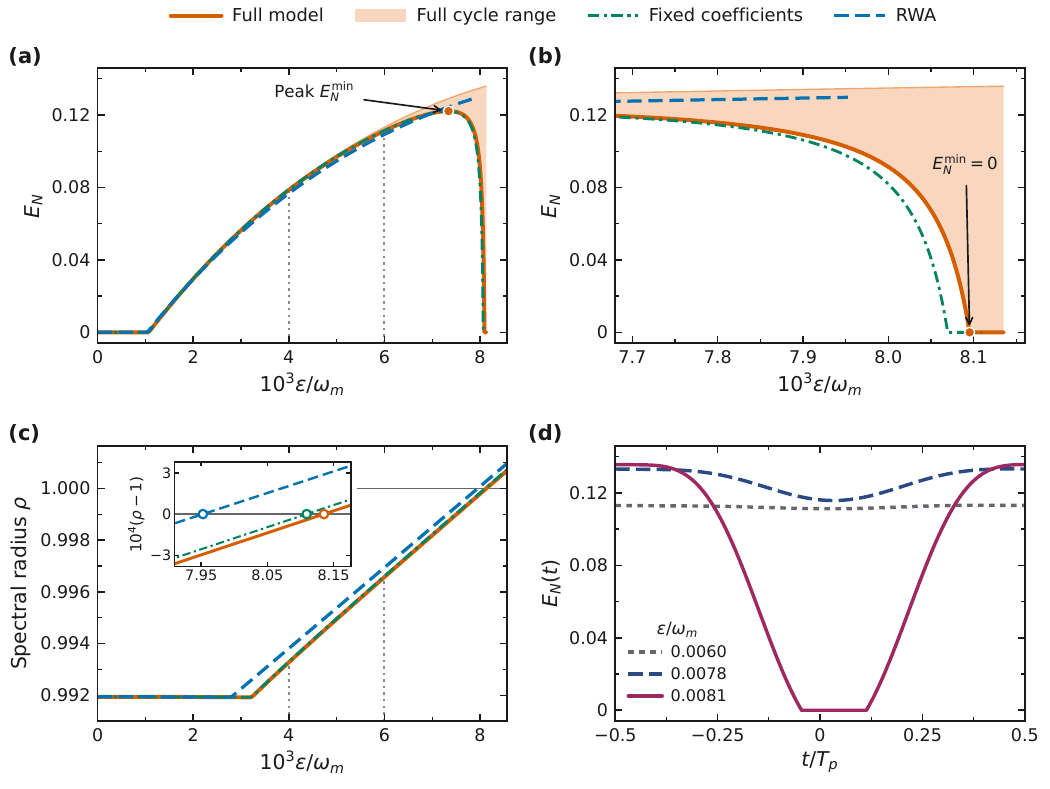}
\caption{Mechanical pair entanglement and stability in the three-site
ring as the parametric gain increases. (a) Minimum logarithmic
negativity over one pump cycle. Shading spans the range from
$E_N^{\min}$ to $E_N^{\max}$ in the full periodic model.
(b) Enlarged view near instability. Orange dots mark the peak of
$E_N^{\min}$ in (a) and its return to zero in (b) for the full model.
(c) Spectral radius $\rho$ of the one-period propagator. The inset
shows where each model reaches $\rho=1$ (open circles).
Vertical dotted lines in (a) and (c) mark the reference gains in
Table~\ref{tab:parameters}. (d) Logarithmic negativity over one
cycle in the full model. The time origin lies at the centre of the
interval to show the entire separable part of the cycle at the
highest gain. All other parameters are given in
Table~\ref{tab:parameters}.}
\label{fig:gain_stability}
\end{figure*}

Starting from Eq.~\eqref{eq:collective_hamiltonian} with the
mean fields fixed, we transform both modes of each pair to a
frame rotating at $\omega_m$. Writing
$d_\mu=e^{-i\omega_m t}\bar d_\mu$ and
$c_\mu=e^{-i\omega_m t}\bar c_\mu$ removes the free mechanical
oscillation and shifts the optical detuning to
$\delta_\mu=\Delta_{\mu,*}+\omega_m$.
Equations~\eqref{eq:operating} and~\eqref{eq:triangle_detunings}
give $\delta_s=0$ for the symmetric mode and $\delta_d=-3J$
for each degenerate mode. Since $G_*$ is real, the interaction
for each mode pair becomes, in units of $\hbar$,
\[
\begin{aligned}
-G_*\Big[&
\bar d_\mu^\dagger\bar c_\mu+\bar c_\mu^\dagger\bar d_\mu\\
&+e^{-2i\omega_m t}\bar d_\mu\bar c_\mu
+e^{2i\omega_m t}\bar d_\mu^\dagger\bar c_\mu^\dagger\Big].
\end{aligned}
\]
The first two terms exchange excitations. The last two are the
counter-rotating terms, which oscillate at $2\omega_m$. For the
parameters in Fig.~\ref{fig:gain_stability}, $G_*$, $\epsilon$,
$|\delta_\mu|$, $\kappa$, and $\gamma_m$ are all small compared
with $\omega_m$. This separation of time scales motivates
neglecting the counter-rotating terms~\cite{R01}. The pump term is stationary in this frame since
$e^{-2i\omega_m t}d_\mu^{\dagger 2}=\bar d_\mu^{\dagger 2}$.
Keeping the stationary terms in Eq.~\eqref{eq:collective_hamiltonian}
gives
\begin{equation}
\begin{aligned}
\frac{H_{\mathrm{RWA}}}{\hbar}
=\sum_\mu\Big[&
-\delta_\mu\bar d_\mu^\dagger\bar d_\mu\\
&-G_*\big(\bar d_\mu^\dagger\bar c_\mu+
\bar c_\mu^\dagger\bar d_\mu\big)\\
&+\frac{i\epsilon}{2}\big(\bar d_\mu^{\dagger 2}-\bar d_\mu^2\big)
\Big].
\end{aligned}
\label{eq:rwa}
\end{equation}
Equation~\eqref{eq:rwa} yields a constant drift matrix.
The rotation leaves the diffusion matrix unchanged because
the two quadratures of each mode experience equal thermal noise.
For a stable system, we therefore set $\dot V=0$ in
Eq.~\eqref{eq:lyap}, reconstruct the mechanical pair covariance
using Eq.~\eqref{eq:triangle_pair}, and evaluate $E_N$ from
Eq.~\eqref{eq:EN}. Returning to the original frame rotates the
quadratures of each resonator locally and leaves $E_N$ unchanged.
The RWA thus predicts $E_N^{\min}=E_N^{\max}$, whereas the two
periodic models allow the entanglement to vary over the cycle.

For each periodic model, we calculate the spectral radius $\rho(P)=\max_i|\lambda_i(P)|$ of the one-period
propagator $P$ in Eq.~\eqref{eq:discrete},
where $\lambda_i(P)$ are its eigenvalues. Stability requires
$\rho(P)<1$. In the RWA, the
propagator in the rotating frame is $\exp(A_{\mathrm{RWA}}T_p)$,
where $A_{\mathrm{RWA}}$ is the drift matrix for the rotating
quadratures $(\bar X_\mu,\bar Y_\mu,\bar q_\mu,\bar p_\mu)$
of $\bar d_\mu$ and $\bar c_\mu$.
Over $T_p=\pi/\omega_m$, the rotation reverses the sign of
every quadrature without changing the moduli of the propagator
eigenvalues. Writing $\lambda_i^{\mathrm{RWA}}$ for the
eigenvalues of $A_{\mathrm{RWA}}$, we thus obtain
\[
\rho_{\mathrm{RWA}}
=\exp\!\left[T_p\max_i\operatorname{Re}\lambda_i^{\mathrm{RWA}}\right].
\]
In each model the stability boundary occurs at $\rho=1$.

For the parameters in Table~\ref{tab:parameters}, the symmetric
mode becomes unstable first in all three models. In the RWA,
the pump reduces the damping of the optical amplitude
quadrature $\bar X_s$, which couples to the mechanical momentum
quadrature $\bar p_s$.
Instability sets in when the gain offsets their combined damping.
As shown in Appendix~\ref{app:threshold}, the threshold is
\[
\epsilon_{\mathrm{th}}^{\mathrm{RWA}}=\frac{\kappa+\gamma_m}{2},
\qquad G_*>\frac{\gamma_m}{2}.
\]
At both reference gains, the narrow shaded band in
Fig.~\ref{fig:gain_stability}(a) shows that entanglement varies
little over a cycle. Relative to the full periodic model, the
RWA underestimates $E_N^{\min}$ by less than $2.50\%$ at each
gain. Retaining the counter-rotating terms with the mean fields
held fixed reduces the discrepancy to less than $0.30\%$.
As the gain increases further, the full model predicts that
$E_N^{\min}$ reaches a peak and begins to fall while all three
models are still stable [Fig.~\ref{fig:gain_stability}(a)].
The minimum eventually vanishes even as $E_N^{\max}$ continues
to rise [Fig.~\ref{fig:gain_stability}(b)]. The RWA predicts
increasing entanglement up to its stability limit. The
fixed-coefficient model recovers the decline in $E_N^{\min}$,
showing that retaining the counter-rotating terms is sufficient
to reproduce this behaviour. Allowing the mean fields to respond
to the pump shifts the loss of persistent entanglement to a
slightly higher gain.

The RWA also predicts the lowest instability threshold
[Fig.~\ref{fig:gain_stability}(c)]. Retaining the counter-rotating
terms raises the threshold, and including the modulation of the
mean fields raises it further. As $\rho$ approaches unity,
fluctuations in the slowest decaying mode persist for many cycles.
A small change in their decay rate can then substantially alter
the noise accumulated from the reservoirs [Eq.~\eqref{eq:discrete}].
By Eq.~\eqref{eq:triangle_pair}, the normalized sum of the
neighbours' quadratures has covariance
$L+C=(2M_s+M_d)/3$, whereas their normalized difference has
covariance $L-C=M_d$. Only the sum contains a contribution
from the symmetric mode.
Near instability, the minimum quadrature variance of the symmetric
mode varies strongly with pump phase, while that of the degenerate
modes changes little. The minimum variance of the sum therefore
becomes much more sensitive to the pump phase than that of the
difference.

Figure~\ref{fig:gain_stability}(d) shows how this phase dependence
affects entanglement in the full model. As the gain increases,
$E_N(t)$ develops a pronounced minimum. At the highest gain in panel~(d),
the smallest symplectic eigenvalue after partial transposition
reaches or exceeds $1/2$ for about $16\%$ of the cycle. The
resonators are separable during this interval even though all
three collective mechanical modes remain squeezed at every sampled
phase. The system is still stable, and the optical fluctuations
remain small compared with the coherent field
(Appendix~\ref{app:checks}). The loss of entanglement during
part of the cycle thus precedes the onset of instability.
We next use the full periodic model to examine whether both
reference gains sustain entanglement in larger rings.

\begin{figure*}[t]
\centering
\includegraphics[width=.96\textwidth]{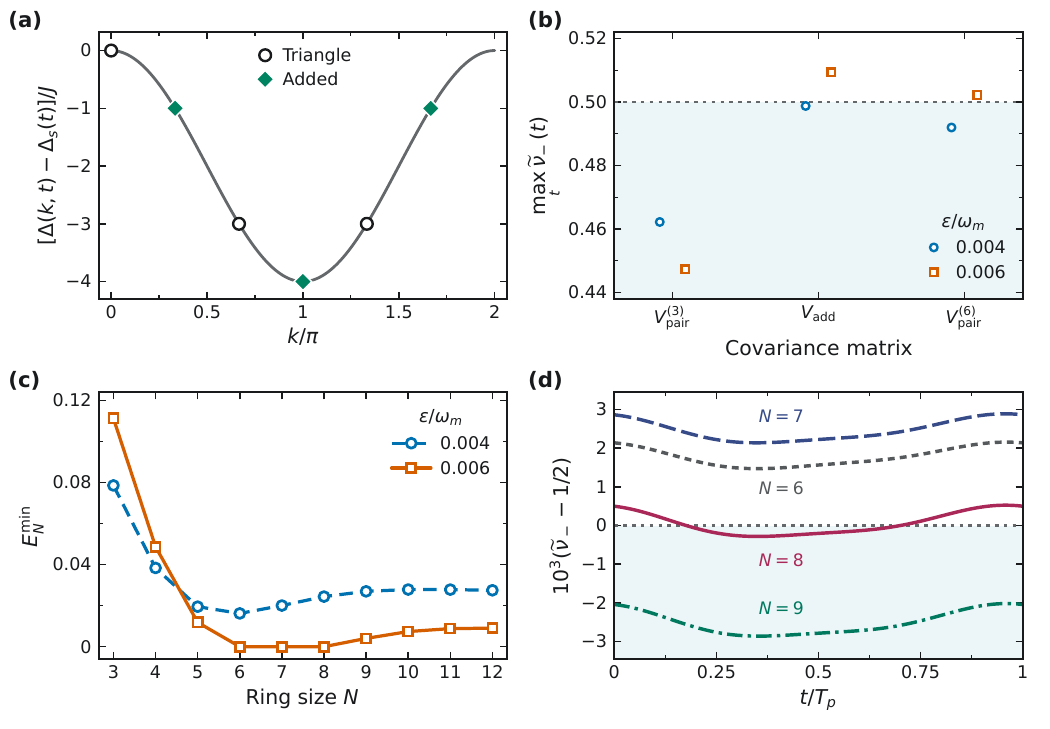}
\caption{Nearest-neighbour entanglement as the ring grows.
(a) Collective optical detunings relative to the symmetric mode.
Circles mark the momenta of the three-site ring. Diamonds mark the
three momenta added on doubling the ring size.
(b) Maximum over a pump cycle of the smaller symplectic eigenvalue
after partial transposition, evaluated for each covariance in
Eq.~\eqref{eq:six_pair_split}.
(c) Minimum logarithmic negativity over a cycle. Lines connect
successive ring sizes to guide the eye.
(d) Signed deviation from the separability threshold at
$\epsilon/\omega_m=0.006$. Shading indicates entanglement
at every sampled phase in (b) and at the indicated phase in (d).
The full periodic calculations use $J/\omega_m=0.01$,
$G_*/\omega_m=0.04$, and $T=40$~mK.}
\label{fig:size_modes}
\end{figure*}

\section{Entanglement in extended rings}\label{sec:results}

We first examine how the choice of pump strength affects
nearest-neighbour entanglement as the discrete optical resonances
of a finite ring approach a continuous band. We then examine how far the entanglement extends
and how it responds to temperature, detuning disorder, and excess
cavity noise.

\subsection{Collective modes and the size dependence of entanglement}
\label{sec:size_modes}

At fixed driving conditions and hopping rate, the equations for
the uniform classical motion at each site [Eqs.~\eqref{eq:mean_b}
and~\eqref{eq:alphadot}] are independent of the ring size.
The allowed collective optical resonances, however, depend on $N$.
To see how this affects entanglement, we determine the
collective modes of the ring and calculate how their fluctuations
combine at neighbouring sites. For each ring size, we use the full
periodic model and check the stability of every collective mode.

Consider a uniform ring of $N$ cavities with unit lattice spacing.
A mode with lattice momentum $k$ has an amplitude proportional to
$e^{ikj}$ at site $j$. The periodic boundary condition $e^{ikN}=1$
restricts the allowed momenta to
\[
k_n=\frac{2\pi n}{N},\qquad n=0,\ldots,N-1.
\]
Since each cavity exchanges photons with its two neighbours, the
hopping matrix adds the amplitudes at the adjacent sites. For a
mode with momentum $k_n$, their sum is
\[
e^{ik_n(j-1)}+e^{ik_n(j+1)}
=2\cos k_n\,e^{ik_nj}.
\]
The corresponding hopping eigenvalue is therefore $2\cos k_n$.
For $0<k_n<\pi$, the momenta $k_n$ and $-k_n$, defined modulo
$2\pi$, share the same eigenvalue. As in the three-site ring, we
choose real collective modes. Combining the two momentum eigenvectors
gives a cosine mode and a sine mode with normalized spatial profiles
\[
u_{j,n}^{(c)}=\sqrt{\frac{2}{N}}\cos(k_nj),\qquad
u_{j,n}^{(s)}=\sqrt{\frac{2}{N}}\sin(k_nj).
\]
The uniform mode at $k_n=0$ has the profile $1/\sqrt{N}$. For even
$N$, the mode at $k_n=\pi$ has the profile $(-1)^j/\sqrt{N}$.

These profiles form the columns of a real orthogonal matrix $U$.
Applying the same transformation to the optical and mechanical
fluctuations in Eq.~\eqref{eq:linearized_interaction} gives the
Hamiltonian in Eq.~\eqref{eq:collective_hamiltonian}, with the sum
now extending over $N$ collective modes. Each optical mode couples
only to the mechanical mode with the same spatial profile. The
coupling $G(t)$ and pump strength $\epsilon$ are common to all
modes. Combining the local detuning with the hopping shift for
eigenvalue $2\cos k_n$ gives the optical detuning
\begin{equation}
\Delta(k_n,t)=\widetilde{\Delta}(t)+2J\cos k_n.
\label{eq:ring_detuning}
\end{equation}
For $N=3$, the allowed momenta $0,\pm2\pi/3$ recover the two
distinct detunings in Eq.~\eqref{eq:triangle_detunings}.

Figure~\ref{fig:size_modes}(a) illustrates how the collective
optical spectrum changes with the ring size. The symmetric mode
corresponds to $k_n=0$. Subtracting its detuning from
Eq.~\eqref{eq:ring_detuning} removes the common time dependence
and gives
\[
\Delta(k_n,t)-\Delta_s(t)=2J(\cos k_n-1).
\]
The curve in Fig.~\ref{fig:size_modes}(a) spans a band of width
$4J$, independent of $N$. The circles mark the three momenta of
the triangle. Doubling the ring size retains these momenta and adds
the three marked by diamonds. At the unpumped operating point,
the original degenerate resonance lies $3J$ above the upper
mechanical sideband. The two additional resonances lie $J$ and $4J$ above
the same sideband. The same pump therefore acts on optical modes with different
detunings, changing the strength and orientation of squeezing in
their mechanical counterparts.

We calculate the periodic covariance of each optomechanical pair
using Eqs.~\eqref{eq:lyap} and~\eqref{eq:discrete}. The cosine
and sine modes formed from $k_n$ and $-k_n$ have identical
detunings and couplings and receive independent noise with the
same statistics. They thus share a mechanical covariance matrix
$M(k_n,t)=M(-k_n,t)$. To determine how these collective fluctuations contribute to
correlations between individual resonators, we return to the site
basis. Let $C_r^{(N)}(t)$ denote the covariance of the mechanical
quadrature vectors $\boldsymbol r_j=(q_j,p_j)^T$ and
$\boldsymbol r_{j+r}$ at sites separated by $r$ lattice spacings.
Using $\boldsymbol r_j=\sum_\mu U_{j\mu}\boldsymbol r_\mu$ and
the absence of correlations between distinct collective modes,
we obtain
\[
\begin{aligned}
C_r^{(N)}(t)
&=\operatorname{Cov}\bigl(\boldsymbol r_j,\boldsymbol r_{j+r}\bigr)\\
&=\sum_{\mu=1}^{N} U_{j\mu}U_{j+r,\mu}M_\mu(t),
\end{aligned}
\]
where $M_\mu(t)$ is the mechanical covariance of collective mode
$\mu$. Since each cosine and sine pair has the same covariance,
the cosine difference identity combines their spatial weights
into $2\cos(k_nr)/N$. Assigning half of this weight to each of
the two momenta and including the nondegenerate modes gives
\begin{equation}
C_r^{(N)}(t)=\frac{1}{N}\sum_{n=0}^{N-1}
\cos(k_nr)\,M(k_n,t).
\label{eq:ring_covariance}
\end{equation}
Setting $r=0$ in Eq.~\eqref{eq:ring_covariance} gives the local
covariance $C_0^{(N)}$, while $r=1$ gives the cross-covariance
$C_1^{(N)}$ between nearest neighbours. Their joint covariance
matrix is therefore
\[
V_{\mathrm{pair}}^{(N)}(t)=
\begin{pmatrix}
C_0^{(N)}(t)&C_1^{(N)}(t)\\
C_1^{(N)}(t)&C_0^{(N)}(t)
\end{pmatrix}.
\]

Equation~\eqref{eq:ring_covariance} generalizes the mechanism in
Eq.~\eqref{eq:triangle_pair}. All momenta carry equal weight in
the local covariance. In the cross-covariance, the weights are
proportional to $\cos k_n$ and can have opposite signs. For
example, a mode at $k_n=\pi/2$ contributes to local noise but
makes no contribution to nearest-neighbour correlations. Adding
sites can therefore change the balance between local fluctuations
and shared correlations.

The same weights determine how the modes enter the entanglement
test. For the normalized sum and difference of the neighbours'
quadratures defined after Eq.~\eqref{eq:triangle_pair},
Eq.~\eqref{eq:ring_covariance} gives
\[
\begin{aligned}
&C_0^{(N)}(t)\pm C_1^{(N)}(t)\\
&\quad=\frac{1}{N}\sum_{n=0}^{N-1}
(1\pm\cos k_n)M(k_n,t).
\end{aligned}
\]
Modes near $k=0$ contribute mainly to the common motion of the
two resonators, while those near $k=\pi$ contribute mainly to
their relative motion.

The three- and six-site rings allow us to isolate the effect
of the added modes. The original momenta $0,\pm2\pi/3$ have
cosine weights $1,-1/2,-1/2$ for nearest neighbours. Inserting
$M(0,t)=M_s(t)$ and $M(\pm2\pi/3,t)=M_d(t)$ into
Eq.~\eqref{eq:ring_covariance} recovers Eq.~\eqref{eq:triangle_pair}.
These three modes retain their covariances in the six-site ring
because their detunings and the classical motion are unchanged.
The added momenta $\pm\pi/3,\pi$ have cosine weights $1/2,1/2,-1$.

To assess the added modes separately, we construct an auxiliary
pair covariance $V_{\mathrm{add}}(t)$ with blocks
\[
C_r^{\mathrm{add}}(t)=\frac{1}{3}
\sum_{k\in\{\pm\pi/3,\pi\}}\cos(kr)M(k,t),
\qquad r=0,1.
\]
Retaining only these three modes halves the canonical commutator
at each site. Rescaling each retained quadrature by $\sqrt{2}$
restores the commutator and changes the covariance prefactor from
$1/6$ to $1/3$. The quadratures of the two neighbours still
commute with one another because the three cosine weights sum to
zero. We can therefore apply the same two-mode entanglement test
to $V_{\mathrm{add}}$. In the physical six-site ring, each
momentum carries a factor $1/6$. Grouping the original and added
momenta in Eq.~\eqref{eq:ring_covariance} gives
\begin{equation}
V_{\mathrm{pair}}^{(6)}(t)
=\frac{1}{2}\bigl[V_{\mathrm{pair}}^{(3)}(t)
+V_{\mathrm{add}}(t)\bigr].
\label{eq:six_pair_split}
\end{equation}
The two groups contribute equally to the covariance at each
pump phase. Since the logarithmic negativity is a nonlinear
function of the covariance, we must combine the matrices before
evaluating the entanglement.

Figure~\ref{fig:size_modes}(b) compares the three covariances in
Eq.~\eqref{eq:six_pair_split}. By Eq.~\eqref{eq:EN}, the minimum
logarithmic negativity over a cycle is determined by the maximum
of $\widetilde{\nu}_-$. A maximum below $1/2$ indicates persistent
entanglement. For the three-site pair, increasing the gain moves
this maximum farther below $1/2$. For the auxiliary pair, it
raises the maximum above $1/2$. For the physical six-site pair,
the maximum rises from $0.492$ to $0.502$ as the gain increases.
Only the weaker pump therefore sustains entanglement throughout
the cycle.

Why can the added modes weaken entanglement? Consider the
normalized sum of the neighbours' quadratures. At the higher gain
and $t=0$, its minimum variance is $0.38$ for the original modes
and $0.35$ for the added modes. The two groups squeeze the sum
along different directions, so a quadrature with little noise
in one group acquires additional noise from the other. Combining
their covariances in Eq.~\eqref{eq:six_pair_split} raises the
minimum variance to $0.41$. In the six-site ring, increasing
the gain reduces the minimum quadrature
variances of both the sum and the difference at every sampled
phase, but increases the variances in the orthogonal directions.
All four variances and the relative orientations of the squeezing
enter the partial-transpose test. This explains how stronger
squeezing can coexist with weaker entanglement between neighbours.

Figure~\ref{fig:size_modes}(c) locates the reversal between four
and five sites. Of the two reference gains, the higher gives the
larger $E_N^{\min}$ for three and four sites, while the lower
gives the larger value for every subsequent size shown. At the
higher gain, $E_N^{\min}$ vanishes for six, seven, and eight sites.
The zero minimum conceals a difference in how entanglement
varies over the cycle. Figure~\ref{fig:size_modes}(d) resolves
this difference by plotting $10^3(\widetilde{\nu}_-(t)-1/2)$.
Negative values indicate entanglement. For six and seven sites,
neighbours are separable at every sampled phase. For eight sites,
they are entangled between the two crossings of the threshold.
For nine sites, they remain entangled throughout the sampled cycle.
With each increase in $N$ from six to nine, the minimum quadrature
variance of the sum decreases at every sampled phase, while that
of the difference increases. The recovery of entanglement thus
accompanies a redistribution of fluctuations between common and
relative motion.

The six- and seven-site rings also illustrate what pairwise
measurements can miss. At the higher gain, all three pairs among
three consecutive resonators are separable, yet each resonator
remains entangled with the other two jointly at every sampled
phase [Fig.~\ref{fig:tripartite}(c)]. By reflection symmetry, the
middle resonator has identical correlations with its two
neighbours [Eq.~\eqref{eq:trip_ring}]. These correlations add in
the normalized sum of the neighbours' quadratures and cancel in
their difference. Since the state is Gaussian, the difference
mode factors out, leaving the middle resonator entangled with
the sum mode. For this three-mode Gaussian state, entanglement
across all three bipartitions also implies genuine tripartite
entanglement within the linearized model
[Appendix~\ref{app:extended}].

\subsection{Large-ring limit, spatial range, and temperature}
\label{sec:range_temperature}

Does the advantage of the weaker pump persist as $N\to\infty$?
To answer this question, we keep the separation $r$ fixed and
take the large-ring limit of Eq.~\eqref{eq:ring_covariance}.
As the allowed momenta fill the optical band, stability must hold
throughout the band. Checking the discrete momenta of a finite
ring alone cannot establish this condition.
\begin{figure*}[t]
\centering
\includegraphics[width=.96\textwidth]{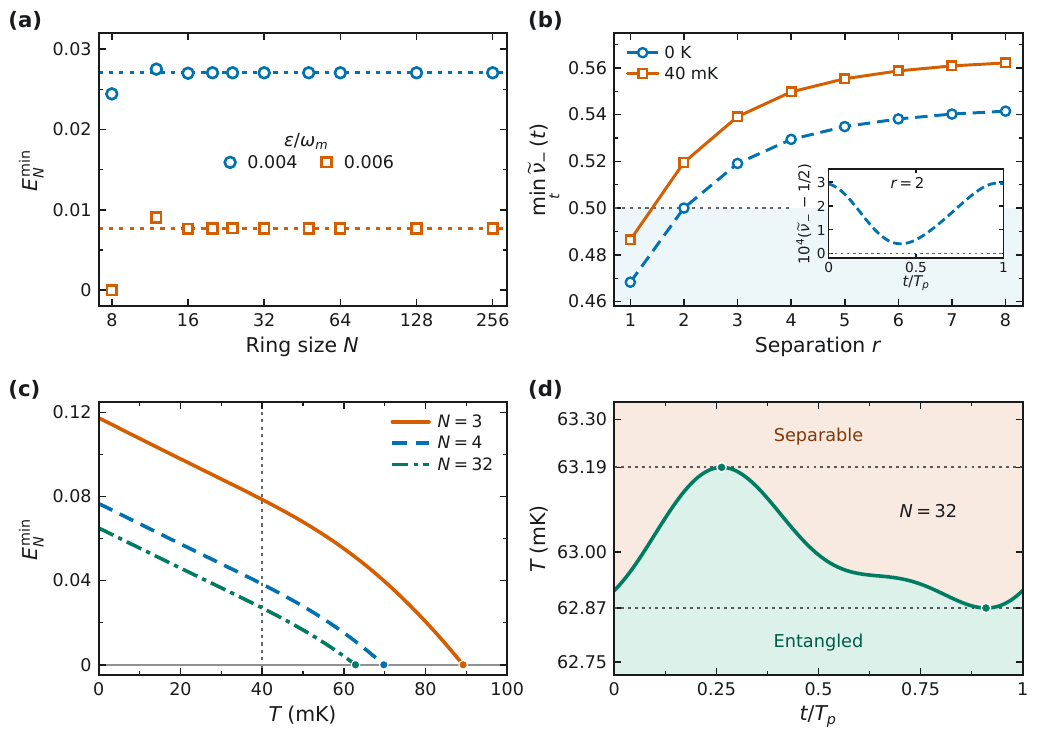}
\caption{Mechanical entanglement in uniform rings.
(a) Minimum nearest-neighbour logarithmic negativity over one
pump cycle at $40$~mK. Symbols show finite rings and dotted lines
give the large-ring limits from Eq.~\eqref{eq:continuum_covariance}.
(b) Minimum over a cycle of the smaller symplectic eigenvalue
after partial transposition, shown for the first eight separations
in a 64-site ring. Shading indicates entanglement during at least
part of the cycle. The inset shows the gap above the separability
threshold for $r=2$ at zero temperature.
(c) Minimum nearest-neighbour logarithmic negativity as a function
of the common bath temperature. Each curve ends where this minimum
first vanishes (dot). The vertical dotted line marks $40$~mK.
(d) Temperature at which nearest neighbours in the 32-site ring
become separable as a function of pump phase. Horizontal dotted lines mark
the extrema of this boundary. Panels (b)--(d) use
$\epsilon/\omega_m=0.004$. All panels use the full periodic model
with $J/\omega_m=0.01$ and $G_*/\omega_m=0.04$.}
\label{fig:range_temperature}
\end{figure*}
The drift matrix depends continuously on $k$ through the detuning
in Eq.~\eqref{eq:ring_detuning}. The one-period propagator $P$
and the accumulated noise $Q$ in Eq.~\eqref{eq:discrete} therefore
vary continuously with $k$. At both gains, the estimated upper
bounds on the spectral radius of $P$ lie below unity across the
entire band (Appendix~\ref{app:checks}). Under this uniform
stability condition, Eq.~\eqref{eq:discrete} has a unique solution
that varies continuously with $k$. Propagating this solution using
Eq.~\eqref{eq:lyap} gives a continuous mechanical covariance
$M(k,t)$ throughout the cycle.

At a fixed pump phase $t$, let $f(k)=\cos(kr)M(k,t)$. Since the
momentum spacing is $\Delta k=2\pi/N$, Eq.~\eqref{eq:ring_covariance}
is a Riemann sum,
\[
\frac{1}{N}\sum_{n=0}^{N-1} f(k_n)
=\frac{\Delta k}{2\pi}\sum_{n=0}^{N-1} f(k_n)
\longrightarrow
\frac{1}{2\pi}\int_0^{2\pi} f(k)\,\mathrm{d}k.
\]
The modes at $k$ and $2\pi-k$ have identical detunings and
mechanical covariances. Since $r$ is an integer, their cosine
weights also agree. Folding the integral onto $[0,\pi]$ gives
\begin{equation}
C_r^{(\infty)}(t)=\frac{1}{\pi}\int_0^\pi
\cos(kr)\,M(k,t)\,\mathrm{d}k.
\label{eq:continuum_covariance}
\end{equation}
Evaluating Eq.~\eqref{eq:continuum_covariance} at $r=0$ and $r=1$
gives the local and shared blocks of the nearest-neighbour
covariance matrix. We use these blocks to calculate the logarithmic
negativity at each phase from Eq.~\eqref{eq:EN}. Since the
integrand is continuous on $[0,\pi]\times[0,T_p]$, the covariance
blocks converge uniformly over the pump cycle. Continuity of the
logarithmic negativity then allows us to take the cycle minimum
either before or after the large-ring limit.

Figure~\ref{fig:range_temperature}(a) shows how the minima for
finite rings approach the limiting values at the two reference
gains. Both limits are positive, so nearest neighbours remain
entangled throughout the cycle. At $40$~mK, the limiting minimum
with the weaker pump is approximately $3.52$ times that with the
stronger pump. The reversal between four and five sites thus
persists in the large-ring limit.

Persistence over time and spatial range are distinct properties.
As the separation $r$ increases, $\cos(kr)$ in
Eq.~\eqref{eq:continuum_covariance} oscillates more rapidly across
the band. Contributions to the cross-covariance increasingly
cancel, and the cross-covariance tends to zero as $r\to\infty$.
The local covariance is independent of $r$. To determine how far
entanglement extends, we ask whether a pair is entangled at
\emph{any} phase. By Eq.~\eqref{eq:EN}, this requires
$\min_t\widetilde{\nu}_-(t)<1/2$.

At the lower gain, we examine all 32 inequivalent separations in
a 64-site ring. Figure~\ref{fig:range_temperature}(b) shows the
first eight. At both zero temperature and $40$~mK, only nearest
neighbours satisfy the criterion. For $r=2$, the cross-covariance
$C_2^{(64)}(t)$ is nonzero at both temperatures, yet the pair
remains separable at every sampled phase. The closest approach
to the threshold occurs at zero temperature. As the inset shows,
even at the most favourable phase $\widetilde{\nu}_-$ exceeds
$1/2$ by approximately $4.05\times10^{-5}$. An independent
calculation on a finer phase grid confirms that this gap remains
positive (Appendix~\ref{app:checks}).

\begin{figure*}[t]
\centering
\includegraphics[width=.96\textwidth]{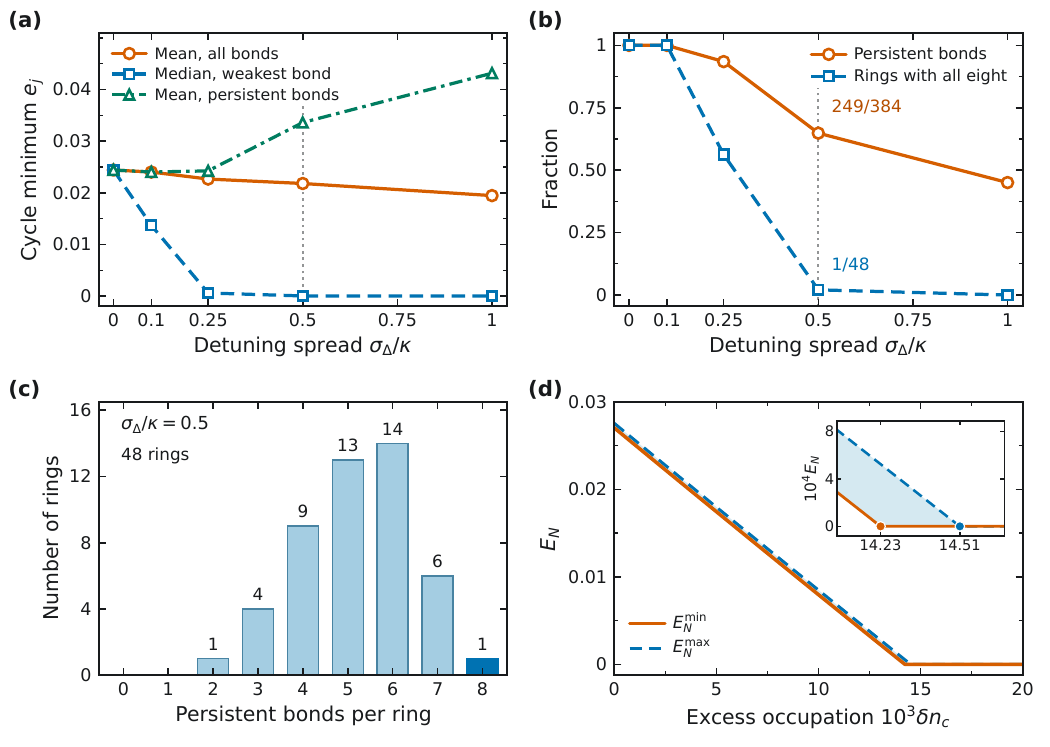}
\caption{Nearest-neighbour entanglement under static detuning disorder and excess cavity noise.
(a)--(c) Eight-site rings. A bond is a neighbouring pair, and $e_j$ is its minimum
logarithmic negativity over a pump cycle. We count a bond as persistent when the sampled
minimum exceeds $10^{-7}$. We rescale the same 48 disorder patterns for each nonzero
spread. Zero spread denotes the uniform ring.
(a) Mean of $e_j$ over all bonds, mean over persistent bonds, and median across rings
of the weakest bond's $e_j$.
(b) Fraction of persistent bonds and fraction of rings with all eight bonds persistent.
(c) Number of rings with each count of persistent bonds at $\sigma_\Delta/\kappa=0.50$,
marked by vertical dotted lines in (a) and (b).
(d) Cycle minimum and maximum of the logarithmic negativity in a uniform 32-site ring.
The cavity reservoirs have excess occupation $\delta n_c$. The inset shows where each
extremum first vanishes. Both horizontal axes give $10^3\delta n_c$.
All panels use $T=40$~mK as the reference temperature, $\epsilon/\omega_m=0.004$,
$J/\omega_m=0.01$, and $G_*/\omega_m=0.04$.}
\label{fig:disorder_noise}
\end{figure*}

We next examine how thermal noise limits nearest-neighbour
entanglement at the lower gain. Raising the common bath temperature
$T$ increases both reservoir occupations and hence the diagonal
entries of $D$ in Eq.~\eqref{eq:lyap}, while leaving $A(t)$
unchanged. The increase in $D$ makes a positive semidefinite
contribution to the noise integral in Eq.~\eqref{eq:discrete}.
Propagation over successive cycles, restriction to a pair of
sites, and reversal of one momentum under partial transposition
all preserve positive semidefiniteness. Thus, once the partially
transposed covariance satisfies the uncertainty relation at a
given phase, the pair remains separable at that phase as $T$
increases.

Figure~\ref{fig:range_temperature}(c) shows that the three-site
ring sustains entanglement throughout the cycle up to a higher
temperature than either of the larger rings shown. Each curve
ends when the pair first becomes separable at one phase.
Entanglement can still survive at other phases. To identify
these phases, we define the critical temperature $T_{\mathrm c}(t)$
by $\widetilde{\nu}_-[t,T_{\mathrm c}(t)]=1/2$.
Figure~\ref{fig:range_temperature}(d) shows this boundary for
the 32-site ring. Its minimum, approximately $62.87$~mK, marks
the endpoint of the corresponding curve in panel~(c). Below
this temperature, neighbours remain entangled throughout the
cycle. Above it, entanglement survives only at phases for which
$T<T_{\mathrm c}(t)$. When $T$ reaches the maximum of the
boundary, approximately $63.19$~mK, the pair becomes separable
throughout the cycle.

\subsection{Robustness against disorder and excess cavity~noise}
\label{sec:disorder_noise}

Translational symmetry makes the thermal boundary in
Fig.~\ref{fig:range_temperature}(d) identical for all neighbouring
pairs in a uniform ring. Variations in cavity frequency break
this symmetry, so entanglement can persist between some neighbours
and disappear between others. We call each neighbouring pair a
bond and compare the fraction of persistent bonds with the
fraction of rings in which every bond remains entangled throughout
the cycle.

We consider an eight-site ring at $40$~mK and the lower reference
gain in Table~\ref{tab:parameters}. Since
$\Delta_j=\omega_l-\omega_{c,j}$, a shift of the cavity resonance
at fixed drive frequency changes the detuning by the opposite
amount. We draw a static detuning offset $\delta_j$ independently
for each site,
\begin{equation}
\Delta_j=\Delta+\delta_j,\qquad
\delta_j\sim\mathcal{U}\bigl[-\sqrt{3}\,\sigma_\Delta,
                              \sqrt{3}\,\sigma_\Delta\bigr],
\label{eq:detuning_disorder}
\end{equation}
where $\Delta$ is the operating detuning in Eq.~\eqref{eq:operating}.
The uniform distribution has zero mean and standard deviation
$\sigma_\Delta$. The eight offsets in a single ring can have
a different sample mean and standard deviation.

We generate 48 independent patterns of eight offsets drawn from
$\mathcal U[-\sqrt{3},\sqrt{3}]$. At each nonzero spread in
Fig.~\ref{fig:disorder_noise}, we rescale these same patterns
by $\sigma_\Delta$ to preserve the relative offsets within each
ring. The drive settings, hopping rate, and reservoir occupations
remain fixed. The different cavity detunings lead to site-dependent
fields $\alpha_j(t)$, couplings $G_j(t)=g_0\alpha_j(t)$, and
effective detunings $\widetilde{\Delta}_j(t)$. These variations
couple the collective modes that evolve independently in the
uniform ring. We therefore solve Eqs.~\eqref{eq:mean_a}
and~\eqref{eq:mean_b} for all sites together and construct the
drift matrix in the site basis [Eq.~\eqref{eq:appendix_drift}].
Every realization satisfies $\rho(P)<1$. We solve
Eq.~\eqref{eq:discrete} for the initial covariance and propagate
it over one cycle using Eq.~\eqref{eq:lyap}.

For the bond connecting sites $j$ and $j+1$, let $e_j$ denote
the minimum logarithmic negativity over a pump cycle. We
identify site $N+1$ with site $1$. Taking the smallest of the
$N$ minima gives $e_{\mathrm{weak}}$ for the weakest bond,
\[
\begin{aligned}
e_j&=\min_{0\leq t\leq T_p}E_N^{(j,j+1)}(t),\\
e_{\mathrm{weak}}&=\min_{1\leq j\leq N}e_j.
\end{aligned}
\]
Thus, $e_j>0$ indicates persistence on bond $j$, and
$e_{\mathrm{weak}}>0$ indicates persistence on every bond.
In the numerical analysis we count a bond as persistent when
its sampled minimum exceeds $10^{-7}$ (Appendix~\ref{app:checks}).

Figure~\ref{fig:disorder_noise}(a) shows that the mean of $e_j$
over all bonds decreases gradually with increasing disorder,
while the median of $e_{\mathrm{weak}}$ across rings falls much
more rapidly. The mean over persistent bonds helps explain this
difference. As their fraction falls, their mean $e_j$ rises,
partly offsetting the decline in the overall average. Since the
set of persistent bonds changes with $\sigma_\Delta$, a rise in
their mean does not imply that disorder enhances entanglement
on any particular bond.
Figure~\ref{fig:disorder_noise}(b) compares the fraction of
persistent bonds with the fraction of rings in which all eight
bonds remain persistent. We count the rings directly because
adjacent bonds share a resonator and their responses can be
correlated. At the smallest nonzero spread, all eight bonds
remain entangled throughout the sampled cycle in every ring.

When the spread reaches half the cavity linewidth, the mean of
$e_j$ over all bonds is only $10.71\%$ below its value in the
uniform ring. Of the 384 bonds, 249 remain persistent, yet only
one of the 48 rings retains persistent entanglement on all
eight bonds. Most rings have five or six persistent bonds
[Fig.~\ref{fig:disorder_noise}(c)]. Thus, a modest reduction in
the average can mask the loss of persistent entanglement on
several bonds in a typical ring. These fractions refer to the
48 patterns sampled here.

Frequency disorder modifies the classical motion as well as the
fluctuations. Excess cavity noise affects only the fluctuations
in our model. Teufel \emph{et al.} observed a finite microwave
cavity occupation at high drive power~\cite{R09}. To isolate
this effect, we return to the uniform 32-site ring and keep the
mechanical baths at $40$~mK. We set the occupation of each cavity
reservoir to $n_c+\delta n_c$, where $n_c$ is the equilibrium
occupation at this temperature and $\delta n_c$ is the excess
occupation. By Eq.~\eqref{eq:lyap}, each cavity quadrature acquires
an additional diffusion term $\kappa\delta n_c$, while the drift
matrix remains unchanged.

Figure~\ref{fig:disorder_noise}(d) shows that the cycle minimum
and maximum of the logarithmic negativity both decrease with
increasing excess occupation. The inset resolves the two thresholds.
At $10^3\delta n_c\simeq14.23$, the minimum first vanishes and
entanglement becomes restricted to part of the cycle. At
$10^3\delta n_c\simeq14.51$, the maximum also vanishes and the
pair becomes separable throughout the cycle.

Comparing these predictions with experiment requires separate
measurements of frequency disorder and cavity noise. For the
linewidth in Table~\ref{tab:parameters}, the spread in
Fig.~\ref{fig:disorder_noise}(c) corresponds to
$\sigma_\Delta/(2\pi)=85$~kHz. Measurements of collective
microwave modes have already allowed the reconstruction of
residual frequency disorder in superconducting optomechanical
lattices~\cite{R51}. To compare with panel~(d), one would measure
the effective cavity bath occupation with the drives applied and
subtract its equilibrium value. Predicting the noise thresholds
for a disordered ring would require treating both effects together.

Joint measurements of the position and momentum quadratures of
two mechanical resonators have enabled reconstruction of their
covariance matrix and direct observation of entanglement~\cite{R26}.
In a ring, repeating these measurements at fixed pump phases over
many cycles would give the covariance of each neighbouring pair
as a function of phase. Applying the partial-transpose test and
evaluating Eq.~\eqref{eq:EN} at each phase would identify which
bonds remain entangled throughout the sampled cycle. Averaging
the covariance over a cycle would discard the phase information
needed for this test.

\section{Conclusion}
We have investigated how the size of an optomechanical array influences the generation and distribution of mechanical entanglement. We considered ring-shaped arrays of cavities coupled through photon hopping, with each cavity driven by identical coherent and parametric fields. This arrangement allows us to increase the array size without changing the classical motion at each site and thereby isolate the role of collective fluctuations. Our central question was whether increasing the pump strength, which can enhance entanglement between neighbouring resonators in a small array, remains an effective strategy as the array grows.

To understand how entanglement arises, we first considered the simplest array of three cavities. Photon hopping separates the collective optical resonances, causing them to respond differently to the same parametric pump. Radiation pressure transfers these differences to the collective mechanical modes, which become squeezed by different amounts and along different directions. Since each resonator participates in these collective modes, its fluctuations depend on how their contributions combine. The local noise is determined by a weighted average of the collective fluctuations, whereas the correlations between neighbouring resonators arise from differences between them. This explains why squeezing all the collective mechanical modes is neither necessary nor sufficient for entanglement between neighbours. Both the strength and relative orientation of the squeezing help determine whether the resulting correlations are sufficient to overcome the local noise.

As the array grows, additional collective modes change the balance between local noise and shared correlations. Each mode contributes to the fluctuations of an individual resonator, while its contribution to the correlations between neighbours can reinforce or oppose those of other modes. Consequently, stronger pumping can enhance mechanical squeezing while reducing entanglement between neighbours. Of the two pump strengths considered, the stronger sustains greater entanglement in the smallest arrays, whereas the weaker becomes more effective in larger arrays. This reversal persists in the large-array limit. Array size also changes how entanglement is shared among resonators. In the three-site array, pairwise and genuine tripartite entanglement coexist. In larger arrays, we identify regimes in which all pairs among three consecutive resonators are separable, yet the three resonators share genuine tripartite entanglement within the linearized Gaussian model. Under these conditions, the middle resonator is entangled with the collective motion of its neighbours. Pairwise measurements alone can therefore overlook entanglement shared among several resonators.

Our results also highlight the importance of examining entanglement throughout the pump cycle. Near the onset of instability, increasing the pump strength can raise the peak entanglement while leaving the resonators separable during part of the cycle. Retaining the counter-rotating terms in the optomechanical interaction is essential for capturing this behaviour. Thermal fluctuations and excess cavity noise further limit the persistence of entanglement, while variations in cavity frequencies can leave some neighbouring pairs separable even when the average entanglement across the array changes only modestly. These predictions could be tested by measuring mechanical fluctuations at successive phases of the pump cycle in arrays of different sizes. More generally, our findings show how the collective motion of an array governs the conversion of optical squeezing into mechanical entanglement. Understanding how these collective modes evolve with array size provides a physical basis for choosing driving conditions that sustain and distribute entanglement across larger optomechanical arrays.

\section*{Acknowledgment}
M. Tahir Naseem acknowledges support from the National Center for Quantum
Computing (NCQC), Pakistan.

\section*{Data Availability}
Requests for data or further information should be addressed to the corresponding author.

\appendix
\section{Periodic covariance, stability, and numerical checks}
\label{app:numerics}

\subsection{Periodic mean fields and covariance matrix}
\label{app:periodic}

We first determine the periodic mean fields that enter the drift
matrix $A(t)$ in Eq.~\eqref{eq:lyap}. We integrate
Eqs.~\eqref{eq:mean_a} and~\eqref{eq:mean_b} over one pump period
and adjust the initial amplitudes until both $\alpha_j(T_p)=
\alpha_j(0)$ and $\beta_j(T_p)=\beta_j(0)$ at every site.
For a uniform ring, we start from the unpumped solution
$(\alpha_*,\beta_*)$ of Sec.~\ref{sec:operating}. For a
disordered ring, we use the uniform periodic solution at the
same gain as the initial guess and solve for all sites together.

The amplitudes determine $G_j=g_0\alpha_j$ and
$\widetilde{\Delta}_j=\Delta_j+2g_0\operatorname{Re}\beta_j$.
We suppress the time arguments and write
$G_j=G_{R,j}+iG_{I,j}$. In the quadratures of
Sec.~\ref{sec:fluctuations}, the optomechanical term in
Eq.~\eqref{eq:linearized_interaction} becomes
\[
-(G_j^*d_j+G_jd_j^\dagger)(c_j+c_j^\dagger)
=-2(G_{R,j}X_j+G_{I,j}Y_j)q_j.
\]
For the pump term we write
$\epsilon e^{-2i\omega_m t}=\epsilon_c-i\epsilon_s$, where
$\epsilon_c=\epsilon\cos(2\omega_m t)$ and
$\epsilon_s=\epsilon\sin(2\omega_m t)$. Including the damping
terms from Eq.~\eqref{eq:master}, we obtain the on-site block
of $A(t)$ in the order $(X_j,Y_j,q_j,p_j)$,
\begin{equation}
\setlength{\arraycolsep}{3pt}
A_{jj}=\begin{pmatrix}
-\kappa/2+\epsilon_c & -\widetilde{\Delta}_j-\epsilon_s & -2G_{I,j} & 0\\
\widetilde{\Delta}_j-\epsilon_s & -\kappa/2-\epsilon_c & 2G_{R,j} & 0\\
0 & 0 & -\gamma_m/2 & \omega_m\\
2G_{R,j} & 2G_{I,j} & -\omega_m & -\gamma_m/2
\end{pmatrix}.
\label{eq:appendix_drift}
\end{equation}
For adjacent sites $j$ and $\ell$, the hopping term $iJd_\ell$ in $\dot d_j$
contributes $-JY_\ell$ to $\dot X_j$ and $JX_\ell$ to
$\dot Y_j$. All other intersite entries vanish. In a uniform
ring, the two neighbours contribute a detuning shift
$2J\cos k$ to the mode of momentum $k$
[Eq.~\eqref{eq:ring_detuning}]. Its drift matrix follows from
Eq.~\eqref{eq:appendix_drift} with
$\widetilde{\Delta}_j$ replaced by
$\widetilde{\Delta}+2J\cos k$. With disorder we retain the
full $4N\times4N$ matrix.

To compute $Q$ in Eq.~\eqref{eq:discrete}, we denote the noise
integral in the general solution of Eq.~\eqref{eq:lyap} by
$Q(t)$. It vanishes at $t=0$ because no noise has yet
accumulated. Differentiating the two propagators in the
integrand gives $A(t)Q(t)+Q(t)A^T(t)$ after integration.
The upper limit contributes $D$ since $\Phi(t,t)=I$.
The propagator and noise covariance therefore obey
\begin{equation}
\begin{aligned}
\dot{\Phi}(t,0)&=A(t)\Phi(t,0), &\Phi(0,0)&=I,\\
\dot Q(t)&=A(t)Q(t)+Q(t)A^T(t)+D, &Q(0)&=0.
\end{aligned}
\label{eq:appendix_propagation}
\end{equation}
At $t=T_p$, Eq.~\eqref{eq:appendix_propagation} gives
$P=\Phi(T_p,0)$ and $Q=Q(T_p)$. If all eigenvalues of $P$
have modulus below unity, we solve Eq.~\eqref{eq:discrete}
for $V(0)$. Using $\Phi(t,0)$ and $Q(t)$ from the same
integration, we recover the covariance at each pump phase,
\[
V(t)=\Phi(t,0)V(0)\Phi^T(t,0)+Q(t).
\]

\subsection{Stability and numerical consistency checks}
\label{app:checks}

We check how accurately the sampled pump phases resolve the
extrema of $E_N(t)$. Reducing the phase spacing by a factor of
eight changes both extrema by less than $5\times10^{-7}$ in
the scans over hopping rate and ring size
[Figs.~\ref{fig:triangle} and~\ref{fig:size_modes}].
Near instability [Fig.~\ref{fig:gain_stability}(b)], the same
refinement shifts the value of $\epsilon/\omega_m$ at which
$E_N^{\min}$ vanishes in the full model by less than
$5\times10^{-10}$.

For the disordered rings in Fig.~\ref{fig:disorder_noise}, we
classify a bond as persistent if $e_j>10^{-7}$. Reducing the
phase spacing by a factor of four leaves every classification
unchanged across all 48 patterns. The smallest positive $e_j$
on the finer grid exceeds the cutoff by more than two orders
of magnitude. To check Eq.~\eqref{eq:ring_covariance}, we also calculate the
nearest-neighbour covariance directly in the site basis. For
rings of four to eight sites at both reference gains, the two
methods agree to within $2\times10^{-12}$ in every matrix
entry at the phases tested.

To check stability between sampled momenta, we divide the
optical band into intervals of the frequency shift
$x=2J(1-\cos k)$. Consider an interval of midpoint $x_0$ and
half-width $h$. By Eq.~\eqref{eq:appendix_drift}, changing $x$
within this interval changes the drift matrix by at most $h$
in the spectral norm. Let $a$ bound the largest eigenvalue of
the symmetric part of the drift matrix throughout the cycle.
Then $\|\Phi(t,s)\|_2\leq e^{a(t-s)}$. Integrating the effect
of the drift change over one period gives
$\|P(x)-P(x_0)\|_2\leq hT_p e^{aT_p}$.
If $S$ diagonalizes $P(x_0)$, taking the norm of
$S^{-1}P(x)S$ gives
\[
\rho[P(x)]\leq\rho[P(x_0)]
+\|S^{-1}\|_2\|S\|_2\,hT_p e^{aT_p}.
\]
We use $a=\epsilon+|G(0)|+g_0|E|T_p$. Indeed, the symmetric
part of the drift has largest eigenvalue at most
$\epsilon+|G(t)|$, and $\epsilon<\kappa/2$ at both reference
gains implies $\mathrm{d}|G|/\mathrm{d}t\leq g_0|E|$ by
Eq.~\eqref{eq:mean_a}. The numerical upper estimate is below
unity on every interval at both gains.
For each gain, 64-point
Gauss--Legendre quadrature of Eq.~\eqref{eq:continuum_covariance}
gives a minimum logarithmic negativity within $10^{-10}$ of
the 256-site result.

For next-nearest neighbours in the 64-site ring at zero
temperature [Fig.~\ref{fig:range_temperature}(b)], the minimum
of $\widetilde{\nu}_-$ exceeds $1/2$ by only
$4.05\times10^{-5}$. To check this small gap, we repeat the
calculation on a finer phase grid, integrating the optical
and mechanical noise contributions together. The minimum changes
by less than $10^{-9}$ and remains above the separability
threshold. Finally, in the uniform 32-site ring at $40$~mK and the lower
reference gain, the full covariance satisfies the quantum
uncertainty relation at every sampled phase. We also compare the optical fluctuation
occupation $\langle d_j^\dagger d_j\rangle$ with
the coherent photon population $|\alpha_j|^2$ at each site.
Their ratio stays below $2.18\times10^{-8}$ at every sampled
phase. In the triangle at the highest gain shown in
Fig.~\ref{fig:gain_stability}(d), the maximum ratio is
$5.75\times10^{-6}$. These checks support linearization at
the stated operating points. Fluctuations grow as the stability
boundary is approached, so the checks do not establish validity
arbitrarily close to that boundary.

\subsection{Stability threshold in the rotating-wave approximation}
\label{app:threshold}

We derive the threshold in Sec.~\ref{sec:gain_stability} by
requiring all drift eigenvalues to have negative real parts.
In the order $(\bar X_\mu,\bar Y_\mu,\bar q_\mu,\bar p_\mu)$,
Eqs.~\eqref{eq:master} and~\eqref{eq:rwa} give
\[
A_\mu^{\mathrm{RWA}}=
\begin{pmatrix}
-\kappa/2+\epsilon&-\delta_\mu&0&-G_*\\
\delta_\mu&-\kappa/2-\epsilon&G_*&0\\
0&-G_*&-\gamma_m/2&0\\
G_*&0&0&-\gamma_m/2
\end{pmatrix}.
\]
For the symmetric mode, $\delta_s=0$. The pump reduces the
damping of $\bar X_s$ and increases that of $\bar Y_s$.
The pairs $(\bar X_s,\bar p_s)$ and $(\bar Y_s,\bar q_s)$
evolve independently. Their eigenvalues $\lambda$ satisfy
\[
\left(\lambda+\frac{\kappa}{2}\mp\epsilon\right)
\left(\lambda+\frac{\gamma_m}{2}\right)+G_*^2=0,
\]
where the upper sign applies to the first pair. Both roots
have negative real parts precisely when the coefficient of
$\lambda$ and the constant term are positive. For
$\epsilon\geq0$ this holds automatically for the second pair.
For the first pair these conditions give, respectively,
\[
\epsilon<\frac{\kappa+\gamma_m}{2},\qquad
\epsilon<\frac{\kappa}{2}+\frac{2G_*^2}{\gamma_m}.
\]
For $G_*>\gamma_m/2$ (Table~\ref{tab:parameters}), the first
bound is tighter. At equality, $\lambda=\pm i\sqrt{G_*^2-\gamma_m^2/4}$.

For either degenerate mode ($\delta_d=-3J$), suppose
$\operatorname{Re}\lambda\geq0$. We eliminate the mechanical
quadratures using the last two rows of the eigenvalue equation.
Setting the determinant of the resulting two-by-two system to zero gives
\[
\left(\lambda+\frac{\kappa}{2}
+\frac{G_*^2}{\lambda+\gamma_m/2}\right)^2
=\epsilon^2-9J^2.
\]
Since $3J>(\kappa+\gamma_m)/2$ for our parameters, the
right-hand side is negative for $0\leq\epsilon\leq(\kappa+\gamma_m)/2$. This requires the
expression in parentheses to be purely imaginary, yet its
real part is positive for $\operatorname{Re}\lambda\geq0$.
Thus both degenerate modes remain stable, and the symmetric
mode sets the threshold
\[
\epsilon_{\mathrm{th}}^{\mathrm{RWA}}=\frac{\kappa+\gamma_m}{2}.
\]

\section{Tripartite mechanical entanglement in optomechanical rings}
\label{app:tripartite}

Can a mechanical resonator remain entangled with its two neighbours
collectively when its reduced state with either neighbour is
separable? We first address this question in the three-site ring,
where symmetry simplifies the calculation. We then use the joint
quadrature fluctuations to test for genuine tripartite entanglement
and examine how the results change when the three resonators form
part of a larger ring.

\begin{figure*}[t]
\centering
\includegraphics[width=.96\textwidth]{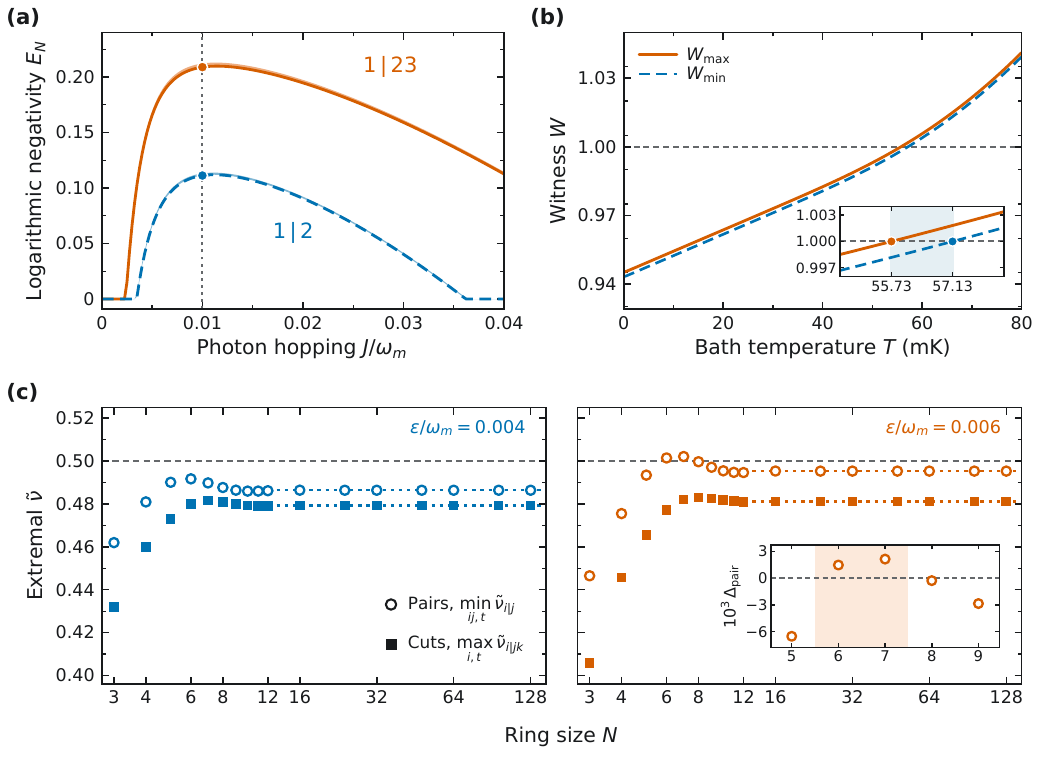}
\caption{Pairwise and tripartite mechanical entanglement in optomechanical rings.
(a) Logarithmic negativity in a three-site ring for a pair ($1|2$) and for one resonator
against both neighbours ($1|23$). Curves show the cycle minima and shading extends to the
maxima. Dots mark the hopping rate used in (b) and (c).
(b) Extrema of the tripartite witness $W(t)$ in the triangle. The witness certifies genuine
tripartite entanglement at every sampled phase when $W_{\max}<1$ and during part of the cycle
when $W_{\min}<1\leq W_{\max}$. The inset resolves the two crossings of the witness bound.
(c) For three consecutive resonators, $\widetilde{\nu}$ denotes the smallest symplectic eigenvalue
after partial transposition. Circles show its minimum over pairs and pump phases, and squares
its maximum over one-versus-two partitions and phases. Dotted lines give the large-ring limits.
The inset shows $\Delta_{\mathrm{pair}}=\min_{ij,t}\widetilde{\nu}_{i|j}-1/2$ at the higher gain.
For $N=6$ and $7$ at this gain, every pair is separable and every one-versus-two partition
is entangled at all sampled phases. We use $\epsilon/\omega_m=0.006$ in (a,b), $T=40$~mK in
(a,c), $J/\omega_m=0.01$ in (b,c), and $G_*/\omega_m=0.04$ throughout.}
\label{fig:tripartite}
\end{figure*}

\subsection{Entanglement across one-versus-two bipartitions}
\label{app:cuts}

The logarithmic negativity $E_{1|2}$ quantifies the
entanglement of resonators 1 and 2 after tracing out resonator
3. To find how strongly resonator 1 is entangled with both
neighbours jointly, we treat resonators 2 and 3 as
one subsystem and calculate $E_{1|23}$. In the triangle,
permutation symmetry makes the bipartitions $1|23$, $2|13$,
and $3|12$ equivalent.

Let $\boldsymbol r_j=(q_j,p_j)^T$. At each pump phase, the
blocks $L$ and $C$ in Eq.~\eqref{eq:triangle_pair} give the
covariance in the order $(\boldsymbol r_1,\boldsymbol r_2,\boldsymbol r_3)$,
\[
V_m=\begin{pmatrix}
L&C&C\\ C&L&C\\ C&C&L
\end{pmatrix}.
\]
We combine the neighbours into sum and difference modes,
$\boldsymbol r_\pm=(\boldsymbol r_2\pm\boldsymbol r_3)/\sqrt{2}$.
This transformation preserves the canonical commutation
relations and acts only within subsystem $23$, so it leaves
$E_{1|23}$ unchanged~\cite{SerafiniLocal2005}.

The correlations with resonator 1 add in the sum mode and
cancel in the difference mode,
\[
\operatorname{Cov}(\boldsymbol r_1,\boldsymbol r_\pm)
=\frac{C\pm C}{\sqrt{2}}.
\]
The sum and difference modes have covariances $L+C$ and
$L-C$, respectively. Their mutual covariance vanishes because
the neighbours have identical local fluctuations and $C=C^T$.
In the order $(\boldsymbol r_1,\boldsymbol r_+,\boldsymbol r_-)$
we obtain
\begin{equation}
V_{1,+,-}=\begin{pmatrix}
L&\sqrt{2}\,C&0\\
\sqrt{2}\,C&L+C&0\\
0&0&L-C
\end{pmatrix}.
\label{eq:trip_sum_difference}
\end{equation}
For a Gaussian state, these vanishing cross-correlations
imply that the difference mode factors out of the joint
state. All entanglement across $1|23$ is therefore between
resonator 1 and the sum mode. To calculate $E_{1|23}$, we partially
transpose the upper $4\times4$ block of
Eq.~\eqref{eq:trip_sum_difference} by reversing the sign of
$p_1$ and apply Eq.~\eqref{eq:EN}.

The distinction between $E_{1|23}$ and $E_{1|2}$ becomes
clear when we write $\boldsymbol r_2=(\boldsymbol r_++\boldsymbol r_-)/\sqrt{2}$.
The difference mode contributes to the local noise of
resonator 2 but carries no correlations with resonator 1.
Consequently, tracing out resonator 3 can leave resonators
1 and 2 separable. At the higher reference gain and the reference hopping rate,
the cycle minima of $E_{1|2}$ and $E_{1|23}$ are $0.11$ and $0.21$, respectively
[Fig.~\ref{fig:tripartite}(a)]. At
$J/\omega_m=0.04$, every pair is separable at every sampled
phase, yet each resonator remains entangled with the other
two jointly. Entanglement across all three bipartitions
establishes \emph{full inseparability}. We return to the
reference hopping rate to test for genuine tripartite
entanglement.

\subsection{Certification of genuine tripartite entanglement}
\label{app:witness}

A three-mode state is \emph{biseparable} if it can be
written as a mixture of product states across $1|23$, $2|13$,
or $3|12$. The mixture may be continuous, and the partition
can vary from one product state to another. Consequently, a general mixed state can be entangled
across each fixed partition and still be biseparable.
A state with no such decomposition has \emph{genuine
tripartite entanglement}.

We seek a test that also applies to non-Gaussian states with finite second moments. For a positive semidefinite
weight matrix $Z(t)$, the trace $\operatorname{Tr}[Z(t)V_m(t)]$ is a weighted sum of quadrature variances. We derive a lower
bound on this sum for all biseparable states~\cite{HyllusEisert2006,Nordgren2022}. A violation
certifies genuine tripartite entanglement. The symmetric and degenerate modes differ in the strength
and orientation of their squeezing (Sec.~\ref{sec:collective_squeezing}). We therefore weight
their fluctuations separately. With $\boldsymbol u_s=(1,1,1)^T/\sqrt{3}$, the projector
$\Pi_s=\boldsymbol u_s\boldsymbol u_s^T$ selects the symmetric mode and $I_3-\Pi_s$ selects the two degenerate modes. We use
\begin{equation}
\begin{aligned}
Z_0&=\Pi_s\otimes H_s+(I_3-\Pi_s)\otimes H_d,\\
H_s&=\begin{pmatrix}49&7\\7&1\end{pmatrix},\qquad
H_d=\begin{pmatrix}15&-7\\-7&26\end{pmatrix}.
\end{aligned}
\label{eq:trip_weights}
\end{equation}
Both $H_s$ and $H_d$ are positive semidefinite, and hence so is $Z_0$. To follow the rotation of the mechanical quadratures, we set
\[Z(t)=\mathcal R(t)Z_0\mathcal R^T(t),\qquad \mathcal R(t)=I_3\otimes e^{\omega_m t\,\Omega_1},\]
where $\Omega_1$ is defined in Sec.~\ref{sec:entanglement}. These local rotations preserve biseparability, so it suffices
to derive the bound for $Z_0$.

In the site basis, $Z_0$ has diagonal blocks $U=(H_s+2H_d)/3$ and off-diagonal blocks $K=(H_s-H_d)/3$.
Consider a product state across $1|23$. Resonator 1 has no correlations with either neighbour. Within subsystem $23$,
the transformation of Appendix~\ref{app:cuts} diagonalizes the weight block, giving $U+K$ for the sum mode and
$U-K=H_d$ for the difference mode. Denoting the three single-mode covariances by $V_1,V_+,V_-$, we obtain
\[\begin{aligned}
\operatorname{Tr}(Z_0V_m)
={}&\operatorname{Tr}(UV_1)+\operatorname{Tr}[(U+K)V_+]\\
&+\operatorname{Tr}(H_dV_-).
\end{aligned}
\]
For each weight $H$ and corresponding covariance $V$, the arithmetic--geometric mean inequality for the eigenvalues of
$H^{1/2}VH^{1/2}$ and the uncertainty relation $\det V\geq1/4$ give
\[\operatorname{Tr}(HV)\geq2\sqrt{\det H\,\det V}\geq\sqrt{\det H}.\]
Summing the three bounds gives the same result for every partition by permutation symmetry of $Z_0$. Mixing product
states adds the covariance of their first moments to the average covariance. This contribution is positive semidefinite
and cannot reduce the weighted sum. Thus every biseparable state satisfies
\begin{equation}
\begin{aligned}
W(t)&=\frac{\operatorname{Tr}[Z(t)V_m(t)]}{b}\geq1,\\
b&=\sqrt{\det U}+\sqrt{\det(U+K)}+\sqrt{\det H_d}.
\end{aligned}
\label{eq:trip_witness}
\end{equation}
A value $W(t)<1$ certifies genuine tripartite entanglement at phase $t$, whereas $W(t)\geq1$ is inconclusive. The bound
is tight. Each weight $H\in\{U,U+K,H_d\}$ is positive definite, and the covariance $V=(\sqrt{\det H}/2)H^{-1}$
saturates the single-mode inequality. A product of single-mode Gaussian states with these covariances for resonator 1 and
the sum and difference modes is biseparable and gives \mbox{$W(0)=1$}.

The integer weights in Eq.~\eqref{eq:trip_weights} can be reproduced by first minimizing $W(0)$ numerically over positive
semidefinite $H_s$ and $H_d$ with $b>0$ at $40$~mK, $J/\omega_m=0.01$,
and $\epsilon/\omega_m=0.006$. A common rescaling leaves $W$ unchanged, so we set $(H_s)_{22}=1$. For each remaining independent
entry, we consider both neighbouring integers. Among the 24 matrix pairs that remain positive semidefinite, the pair in
Eq.~\eqref{eq:trip_weights} gives the smallest cycle maximum $W_{\max}$. We keep these weights fixed as the temperature
varies.

At $40$~mK, $W_{\max}\simeq0.98$, so the witness certifies
genuine tripartite entanglement at every sampled phase
[Fig.~\ref{fig:tripartite}(b)]. All three pairs are also
entangled throughout the cycle [Fig.~\ref{fig:tripartite}(a)].
As the temperature rises, $W_{\max}$ reaches unity at
approximately $55.73$~mK. Certification then holds for only
part of the cycle. When the cycle minimum $W_{\min}$ reaches
unity at approximately $57.13$~mK, the witness becomes
inconclusive at every phase. Genuine tripartite
entanglement may persist above this temperature.

\subsection{Tripartite correlations in extended rings}
\label{app:extended}

At the higher reference gain, nearest neighbours are separable
in the six- and seven-site rings [Fig.~\ref{fig:size_modes}(d)].
To test whether a resonator remains entangled with both
neighbours jointly, we label three consecutive sites $A,B,C$,
with $B$ in the middle. Tracing out the optical modes and the
remaining resonators leaves a Gaussian state with covariance
\begin{equation}
V_{ABC}=\begin{pmatrix}
C_0&C_1&C_2\\ C_1&C_0&C_1\\ C_2&C_1&C_0
\end{pmatrix},
\label{eq:trip_ring}
\end{equation}
where $C_r=C_r^{(N)}(t)$ is the block in
Eq.~\eqref{eq:ring_covariance}. Here $C_0$ describes local fluctuations,
while $C_1$ and $C_2$ describe correlations between adjacent
sites and between the two end sites, respectively.

Reflection symmetry makes $A|BC$ and $C|AB$ equivalent. For
$B|AC$, we introduce $\boldsymbol r_\pm=(\boldsymbol r_A\pm\boldsymbol r_C)/\sqrt{2}$
as in Appendix~\ref{app:cuts}. In the order
$(\boldsymbol r_B,\boldsymbol r_+,\boldsymbol r_-)$,
Eq.~\eqref{eq:trip_ring} becomes
\[
V_{B,+,-}=\begin{pmatrix}
C_0&\sqrt{2}\,C_1&0\\
\sqrt{2}\,C_1&C_0+C_2&0\\
0&0&C_0-C_2
\end{pmatrix}.
\]
This transformation acts only within $AC$ and preserves the
entanglement across $B|AC$. The correlations of $B$ with its
neighbours add in the sum mode and cancel in the difference mode. Since the state is
Gaussian, the difference mode factors out. The entanglement
across $B|AC$ is therefore exactly that between $B$ and the sum
mode, whose fluctuations depend on $C_2$ even when $A$ and $C$
are separable.

For each pair $ij$ and each partition $i|jk$, we reverse the
sign of $p_i$ to implement partial transposition. Let
$\widetilde{\nu}_{i|j}(t)$ and $\widetilde{\nu}_{i|jk}(t)$
denote the respective smallest symplectic eigenvalues after
this operation. For these Gaussian states, the two subsystems
are entangled if and only if the corresponding value is below
$1/2$~\cite{GiedkeThree2001}. We therefore examine two extrema,
\[
\begin{aligned}
\widetilde{\nu}_{\mathrm{pair}}^{\min}
 &=\min_{0\leq t\leq T_p}\ \min_{ij\in\{AB,BC,AC\}}
 \widetilde{\nu}_{i|j}(t),\\
\widetilde{\nu}_{\mathrm{cut}}^{\max}
 &=\max_{0\leq t\leq T_p}\ \max_{i\in\{A,B,C\}}
 \widetilde{\nu}_{i|jk}(t),
\end{aligned}
\]
where $j$ and $k$ in the second line are the two remaining
sites. If the minimum over pairs and phases is at least
$1/2$, every pair is separable throughout the cycle. If the
maximum over partitions and phases is below $1/2$, each
resonator remains entangled with the other two jointly.

At the higher gain, both conditions hold for $N=6$ and $7$
[Fig.~\ref{fig:tripartite}(c)]. The inset resolves the small
positive gap between $\widetilde{\nu}_{\mathrm{pair}}^{\min}$
and $1/2$. Thus, at every sampled phase, the three-mode state
is fully inseparable even though all three reduced pairs are
separable.

For a general mixed state, full inseparability alone cannot
rule out a mixture of states separable across different
partitions (Appendix~\ref{app:witness}). The fixed witness in
Eq.~\eqref{eq:trip_witness} is also inconclusive here, since
$W(t)\geq1$ at every sampled phase for both sizes.

Tracing out the other modes preserves Gaussianity. This
property allows a stronger conclusion in the linearized model. Two recent
preprints report that a biseparable Gaussian state of finitely
many modes must be separable across at least one fixed
bipartition, even if its decomposition includes non-Gaussian
states~\cite{Yang2026,ShchukinVanLoock2026}. Since
$\widetilde{\nu}_{\mathrm{cut}}^{\max}<1/2$, none of the three
partitions is separable. Applying the Gaussian-state result therefore
establishes genuine tripartite entanglement within the
linearized model at each sampled phase in both rings.

At the same gain, nearest neighbours are entangled during
part of the cycle for $N=8$ and at every sampled phase for $N=9$ [Fig.~\ref{fig:size_modes}(d)]. All three bipartitions
remain entangled in both cases. The dotted lines in
Fig.~\ref{fig:tripartite}(c) give the large-ring limits of the two
extrema, obtained by inserting the continuum blocks of
Eq.~\eqref{eq:continuum_covariance} at $r=0,1,2$ into
Eq.~\eqref{eq:trip_ring}.

\bibliography{array_entanglement}

@article{R01,
  author={Aspelmeyer, Markus and Kippenberg, Tobias J. and Marquardt, Florian},
  title={{Cavity optomechanics}},
  journal={Rev. Mod. Phys.},
  volume={86},
  pages={1391-1452},
  year={2014},
  doi={10.1103/revmodphys.86.1391}
}

@article{R02,
  author={Barzanjeh, Shabir and Xuereb, Andr{\'{e}} and Gr{\"{o}}blacher, Simon and Paternostro, Mauro and Regal, Cindy A. and Weig, Eva M.},
  title={{Optomechanics for quantum technologies}},
  journal={Nat. Phys.},
  volume={18},
  pages={15-24},
  year={2022},
  doi={10.1038/s41567-021-01402-0}
}

@article{R04,
  author={Kippenberg, T. J. and Vahala, K. J.},
  title={{Cavity Optomechanics: Back-Action at the Mesoscale}},
  journal={Science},
  volume={321},
  pages={1172-1176},
  year={2008},
  doi={10.1126/science.1156032}
}

@article{R06,
  author={Marquardt, Florian and Chen, Joe P. and Clerk, A. A. and Girvin, S. M.},
  title={{Quantum Theory of Cavity-Assisted Sideband Cooling of Mechanical Motion}},
  journal={Phys. Rev. Lett.},
  volume={99},
  pages={093902},
  year={2007},
  doi={10.1103/physrevlett.99.093902}
}

@article{R07,
  author={Wilson-Rae, I. and Nooshi, N. and Zwerger, W. and Kippenberg, T. J.},
  title={{Theory of Ground State Cooling of a Mechanical Oscillator Using Dynamical Backaction}},
  journal={Phys. Rev. Lett.},
  volume={99},
  pages={093901},
  year={2007},
  doi={10.1103/physrevlett.99.093901}
}

@article{R09,
  author={Teufel, J. D. and Donner, T. and Li, Dale and Harlow, J. W. and Allman, M. S. and Cicak, K. and Sirois, A. J. and Whittaker, J. D. and Lehnert, K. W. and Simmonds, R. W.},
  title={{Sideband cooling of micromechanical motion to the quantum ground state}},
  journal={Nature},
  volume={475},
  pages={359-363},
  year={2011},
  doi={10.1038/nature10261}
}

@article{R10,
  author={Chan, Jasper and Alegre, T. P. Mayer and Safavi-Naeini, Amir H. and Hill, Jeff T. and Krause, Alex and Gr{\"{o}}blacher, Simon and Aspelmeyer, Markus and Painter, Oskar},
  title={{Laser cooling of a nanomechanical oscillator into its quantum ground state}},
  journal={Nature},
  volume={478},
  pages={89-92},
  year={2011},
  doi={10.1038/nature10461}
}

@article{R11,
  author={O'Connell, A. D. and Hofheinz, M. and Ansmann, M. and Bialczak, Radoslaw C. and Lenander, M. and Lucero, Erik and Neeley, M. and Sank, D. and Wang, H. and Weides, M. and Wenner, J. and Martinis, John M. and Cleland, A. N.},
  title={{Quantum ground state and single-phonon control of a mechanical resonator}},
  journal={Nature},
  volume={464},
  pages={697-703},
  year={2010},
  doi={10.1038/nature08967}
}

@article{R12,
  author={Verhagen, E. and Del{\'{e}}glise, S. and Weis, S. and Schliesser, A. and Kippenberg, T. J.},
  title={{Quantum-coherent coupling of a mechanical oscillator to an optical cavity mode}},
  journal={Nature},
  volume={482},
  pages={63-67},
  year={2012},
  doi={10.1038/nature10787}
}

@article{R13,
  author={Teufel, J. D. and Li, Dale and Allman, M. S. and Cicak, K. and Sirois, A. J. and Whittaker, J. D. and Simmonds, R. W.},
  title={{Circuit cavity electromechanics in the strong-coupling regime}},
  journal={Nature},
  volume={471},
  pages={204-208},
  year={2011},
  doi={10.1038/nature09898}
}

@article{R18,
  author={Purdy, T. P. and Peterson, R. W. and Regal, C. A.},
  title={{Observation of Radiation Pressure Shot Noise on a Macroscopic Object}},
  journal={Science},
  volume={339},
  pages={801-804},
  year={2013},
  doi={10.1126/science.1231282}
}

@article{R19,
  author={Mancini, Stefano and Giovannetti, Vittorio and Vitali, David and Tombesi, Paolo},
  title={{Entangling Macroscopic Oscillators Exploiting Radiation Pressure}},
  journal={Phys. Rev. Lett.},
  volume={88},
  pages={120401},
  year={2002},
  doi={10.1103/physrevlett.88.120401}
}

@article{R20,
  author={Vitali, D. and Gigan, S. and Ferreira, A. and B{\"{o}}hm, H. R. and Tombesi, P. and Guerreiro, A. and Vedral, V. and Zeilinger, A. and Aspelmeyer, M.},
  title={{Optomechanical Entanglement between a Movable Mirror and a Cavity Field}},
  journal={Phys. Rev. Lett.},
  volume={98},
  pages={030405},
  year={2007},
  doi={10.1103/physrevlett.98.030405}
}

@article{R21,
  author={Genes, C. and Mari, A. and Tombesi, P. and Vitali, D.},
  title={{Robust entanglement of a micromechanical resonator with output optical fields}},
  journal={Phys. Rev. A},
  volume={78},
  pages={032316},
  year={2008},
  doi={10.1103/physreva.78.032316}
}

@article{R22,
  author={Liao, Jie-Qiao and Wu, Qin-Qin and Nori, Franco},
  title={{Entangling two macroscopic mechanical mirrors in a two-cavity optomechanical system}},
  journal={Phys. Rev. A},
  volume={89},
  pages={014302},
  year={2014},
  doi={10.1103/physreva.89.014302}
}

@article{R23,
  author={Palomaki, T. A. and Teufel, J. D. and Simmonds, R. W. and Lehnert, K. W.},
  title={{Entangling Mechanical Motion with Microwave Fields}},
  journal={Science},
  volume={342},
  pages={710-713},
  year={2013},
  doi={10.1126/science.1244563}
}

@article{R24,
  author={Ockeloen-Korppi, C. F. and Damsk{\"{a}}gg, E. and Pirkkalainen, J.-M. and Asjad, M. and Clerk, A. A. and Massel, F. and Woolley, M. J. and Sillanp{\"{a}}{\"{a}}, M. A.},
  title={{Stabilized entanglement of massive mechanical oscillators}},
  journal={Nature},
  volume={556},
  pages={478-482},
  year={2018},
  doi={10.1038/s41586-018-0038-x}
}

@article{R25,
  author={Riedinger, Ralf and Wallucks, Andreas and Marinkovi{\'{c}}, Igor and L{\"{o}}schnauer, Clemens and Aspelmeyer, Markus and Hong, Sungkun and Gr{\"{o}}blacher, Simon},
  title={{Remote quantum entanglement between two micromechanical oscillators}},
  journal={Nature},
  volume={556},
  pages={473-477},
  year={2018},
  doi={10.1038/s41586-018-0036-z}
}

@article{R26,
  author={Kotler, Shlomi and Peterson, Gabriel A. and Shojaee, Ezad and Lecocq, Florent and Cicak, Katarina and Kwiatkowski, Alex and Geller, Shawn and Glancy, Scott and Knill, Emanuel and Simmonds, Raymond W. and Aumentado, Jos{\'{e}} and Teufel, John D.},
  title={{Direct observation of deterministic macroscopic entanglement}},
  journal={Science},
  volume={372},
  pages={622-625},
  year={2021},
  doi={10.1126/science.abf2998}
}

@article{R28,
  author={Mercier de L{\'{e}}pinay, Laure and Ockeloen-Korppi, Caspar F. and Woolley, Matthew J. and Sillanp{\"{a}}{\"{a}}, Mika A.},
  title={{Quantum mechanics--free subsystem with mechanical oscillators}},
  journal={Science},
  volume={372},
  pages={625-629},
  year={2021},
  doi={10.1126/science.abf5389}
}

@article{R29,
  author={Agarwal, G. S. and Huang, Sumei},
  title={{Strong mechanical squeezing and its detection}},
  journal={Phys. Rev. A},
  volume={93},
  pages={043844},
  year={2016},
  doi={10.1103/physreva.93.043844}
}

@article{R30,
  author={Wollman, E. E. and Lei, C. U. and Weinstein, A. J. and Suh, J. and Kronwald, A. and Marquardt, F. and Clerk, A. A. and Schwab, K. C.},
  title={{Quantum squeezing of motion in a mechanical resonator}},
  journal={Science},
  volume={349},
  pages={952-955},
  year={2015},
  doi={10.1126/science.aac5138}
}

@article{R31,
  author={Pirkkalainen, J.-M. and Damsk{\"{a}}gg, E. and Brandt, M. and Massel, F. and Sillanp{\"{a}}{\"{a}}, M. A.},
  title={{Squeezing of Quantum Noise of Motion in a Micromechanical Resonator}},
  journal={Phys. Rev. Lett.},
  volume={115},
  pages={243601},
  year={2015},
  doi={10.1103/physrevlett.115.243601}
}

@article{R32,
  author={Lecocq, F. and Clark, J. B. and Simmonds, R. W. and Aumentado, J. and Teufel, J. D.},
  title={{Quantum Nondemolition Measurement of a Nonclassical State of a Massive Object}},
  journal={Phys. Rev. X},
  volume={5},
  pages={041037},
  year={2015},
  doi={10.1103/physrevx.5.041037}
}

@article{R33,
  author={Lei, C. U. and Weinstein, A. J. and Suh, J. and Wollman, E. E. and Kronwald, A. and Marquardt, F. and Clerk, A. A. and Schwab, K. C.},
  title={{Quantum Nondemolition Measurement of a Quantum Squeezed State Beyond the 3 dB Limit}},
  journal={Phys. Rev. Lett.},
  volume={117},
  pages={100801},
  year={2016},
  doi={10.1103/physrevlett.117.100801}
}

@article{R34,
  author={Kronwald, Andreas and Marquardt, Florian and Clerk, Aashish A.},
  title={{Arbitrarily large steady-state bosonic squeezing via dissipation}},
  journal={Phys. Rev. A},
  volume={88},
  pages={063833},
  year={2013},
  doi={10.1103/physreva.88.063833}
}

@article{R35,
  author={Wang, Ying-Dan and Clerk, Aashish A.},
  title={{Reservoir-Engineered Entanglement in Optomechanical Systems}},
  journal={Phys. Rev. Lett.},
  volume={110},
  pages={253601},
  year={2013},
  doi={10.1103/physrevlett.110.253601}
}

@article{R36,
  author={Woolley, M. J. and Clerk, A. A.},
  title={{Two-mode squeezed states in cavity optomechanics via engineering of a single reservoir}},
  journal={Phys. Rev. A},
  volume={89},
  pages={063805},
  year={2014},
  doi={10.1103/physreva.89.063805}
}

@article{R38,
  author={Asjad, Muhammad and Zippilli, Stefano and Vitali, David},
  title={{Mechanical Einstein-Podolsky-Rosen entanglement with a finite-bandwidth squeezed reservoir}},
  journal={Phys. Rev. A},
  volume={93},
  pages={062307},
  year={2016},
  doi={10.1103/physreva.93.062307}
}

@article{R39,
  author={Zippilli, Stefano and Li, Jie and Vitali, David},
  title={{Steady-state nested entanglement structures in harmonic chains with single-site squeezing manipulation}},
  journal={Phys. Rev. A},
  volume={92},
  pages={032319},
  year={2015},
  doi={10.1103/physreva.92.032319}
}

@article{R40,
  author={Chen, Rong-Xin and Liao, Chang-Geng and Lin, Xiu-Min},
  title={{Dissipative generation of significant amount of mechanical entanglement in a coupled optomechanical system}},
  journal={Sci. Rep.},
  volume={7},
  pages={14497},
  year={2017},
  doi={10.1038/s41598-017-15032-1}
}

@article{R41,
  author={Hu, Chang-Sheng and Huang, Xi-Rong and Shen, Li-Tuo and Yang, Zhen-Biao and Wu, Huai-Zhi},
  title={{Enhancement of entanglement in distant micromechanical mirrors using parametric interactions}},
  journal={Eur. Phys. J. D},
  volume={71},
  pages={24},
  year={2017},
  doi={10.1140/epjd/e2016-70543-4}
}

@article{R42,
  author={Hao, X. Z. and Zhang, X. Y. and Zhou, Y. H. and Li, Wenlin and Hou, S. C. and Yi, X. X.},
  title={{Dynamical bipartite and tripartite entanglement of mechanical oscillators in an optomechanical array}},
  journal={Phys. Rev. A},
  volume={104},
  pages={053515},
  year={2021},
  doi={10.1103/physreva.104.053515}
}

@article{R43,
  author={Heinrich, Georg and Ludwig, Max and Qian, Jiang and Kubala, Bj{\"{o}}rn and Marquardt, Florian},
  title={{Collective Dynamics in Optomechanical Arrays}},
  journal={Phys. Rev. Lett.},
  volume={107},
  pages={043603},
  year={2011},
  doi={10.1103/physrevlett.107.043603}
}

@article{R44,
  author={Ludwig, Max and Marquardt, Florian},
  title={{Quantum Many-Body Dynamics in Optomechanical Arrays}},
  journal={Phys. Rev. Lett.},
  volume={111},
  pages={073603},
  year={2013},
  doi={10.1103/physrevlett.111.073603}
}

@article{R45,
  author={Xuereb, Andr{\'{e}} and Genes, Claudiu and Dantan, Aur{\'{e}}lien},
  title={{Strong Coupling and Long-Range Collective Interactions in Optomechanical Arrays}},
  journal={Phys. Rev. Lett.},
  volume={109},
  pages={223601},
  year={2012},
  doi={10.1103/physrevlett.109.223601}
}

@article{R46,
  author={Xuereb, Andr{\'{e}} and Genes, Claudiu and Pupillo, Guido and Paternostro, Mauro and Dantan, Aur{\'{e}}lien},
  title={{Reconfigurable Long-Range Phonon Dynamics in Optomechanical Arrays}},
  journal={Phys. Rev. Lett.},
  volume={112},
  pages={133604},
  year={2014},
  doi={10.1103/physrevlett.112.133604}
}

@article{R47,
  author={Schmidt, Michael and Ludwig, Max and Marquardt, Florian},
  title={{Optomechanical circuits for nanomechanical continuous variable quantum state processing}},
  journal={New J. Phys.},
  volume={14},
  pages={125005},
  year={2012},
  doi={10.1088/1367-2630/14/12/125005}
}

@article{R48,
  author={Akram, Uzma and Munro, William and Nemoto, Kae and Milburn, G. J.},
  title={{Photon-phonon entanglement in coupled optomechanical arrays}},
  journal={Phys. Rev. A},
  volume={86},
  pages={042306},
  year={2012},
  doi={10.1103/physreva.86.042306}
}

@article{R49,
  author={Tomadin, A. and Diehl, S. and Lukin, M. D. and Rabl, P. and Zoller, P.},
  title={{Reservoir engineering and dynamical phase transitions in optomechanical arrays}},
  journal={Phys. Rev. A},
  volume={86},
  pages={033821},
  year={2012},
  doi={10.1103/physreva.86.033821}
}

@article{R50,
  author={Peano, V. and Brendel, C. and Schmidt, M. and Marquardt, F.},
  title={{Topological Phases of Sound and Light}},
  journal={Phys. Rev. X},
  volume={5},
  pages={031011},
  year={2015},
  doi={10.1103/physrevx.5.031011}
}

@article{R51,
  author={Youssefi, Amir and Kono, Shingo and Bancora, Andrea and Chegnizadeh, Mahdi and Pan, Jiahe and Vovk, Tatiana and Kippenberg, Tobias J.},
  title={{Topological lattices realized in superconducting circuit optomechanics}},
  journal={Nature},
  volume={612},
  pages={666-672},
  year={2022},
  doi={10.1038/s41586-022-05367-9}
}

@article{R52,
  author={Schmidt, M and Peano, V and Marquardt, F},
  title={{Optomechanical Dirac physics}},
  journal={New J. Phys.},
  volume={17},
  pages={023025},
  year={2015},
  doi={10.1088/1367-2630/17/2/023025}
}

@article{R53,
  author={Weedbrook, Christian and Pirandola, Stefano and Garc{\'{i}}a-Patr{\'{o}}n, Ra{\'{u}}l and Cerf, Nicolas J. and Ralph, Timothy C. and Shapiro, Jeffrey H. and Lloyd, Seth},
  title={{Gaussian quantum information}},
  journal={Rev. Mod. Phys.},
  volume={84},
  pages={621-669},
  year={2012},
  doi={10.1103/revmodphys.84.621}
}

@article{R54,
  author={Simon, R.},
  title={{Peres-Horodecki Separability Criterion for Continuous Variable Systems}},
  journal={Phys. Rev. Lett.},
  volume={84},
  pages={2726-2729},
  year={2000},
  doi={10.1103/physrevlett.84.2726}
}

@article{R56,
  author={Vidal, G. and Werner, R. F.},
  title={{Computable measure of entanglement}},
  journal={Phys. Rev. A},
  volume={65},
  pages={032314},
  year={2002},
  doi={10.1103/physreva.65.032314}
}

@article{R57,
  author={Serafini, Alessio and Illuminati, Fabrizio and Paris, Matteo G. A. and De Siena, Silvio},
  title={{Entanglement and purity of two-mode Gaussian states in noisy channels}},
  journal={Phys. Rev. A},
  volume={69},
  pages={022318},
  year={2004},
  doi={10.1103/physreva.69.022318}
}

@article{R58,
  author={Adesso, Gerardo and Illuminati, Fabrizio},
  title={{Entanglement in continuous-variable systems: recent advances and current perspectives}},
  journal={J. Phys. A: Math. Theor.},
  volume={40},
  pages={7821-7880},
  year={2007},
  doi={10.1088/1751-8113/40/28/s01}
}

@article{Pietikainen2020,
  author = {Pietik{\"a}inen, Iivari and {\v{C}}ernot{\'{i}}k, Ond{\v{r}}ej and Filip, Radim},
  title = {Combining {Floquet} and {Lyapunov} techniques for time-dependent problems in optomechanics and electromechanics},
  journal = {New J. Phys.},
  volume = {22},
  pages = {063019},
  year = {2020},
  doi = {10.1088/1367-2630/ab8cab}
}

@article{Wolf2003,
  author = {Wolf, Michael M. and Eisert, Jens and Plenio, Martin B.},
  title = {Entangling Power of Passive Optical Elements},
  journal = {Phys. Rev. Lett.},
  volume = {90},
  pages = {047904},
  year = {2003},
  doi = {10.1103/PhysRevLett.90.047904}
}

@article{Bemani2019,
  author = {Bemani, F. and Roknizadeh, R. and Motazedifard, A. and Naderi, M. H. and Vitali, D.},
  title = {Quantum correlations in optomechanical crystals},
  journal = {Phys. Rev. A},
  volume = {99},
  pages = {063814},
  year = {2019},
  doi = {10.1103/PhysRevA.99.063814}
}

@article{Wollack2022,
  author = {Wollack, E. Alex and Cleland, Agnetta Y. and Gruenke, Rachel G. and Wang, Zhaoyou and Arrangoiz-Arriola, Patricio and Safavi-Naeini, Amir H.},
  title = {Quantum state preparation and tomography of entangled mechanical resonators},
  journal = {Nature},
  volume = {604},
  pages = {463--467},
  year = {2022},
  doi = {10.1038/s41586-022-04500-y}
}

@article{Hu2020,
  author = {Hu, Chang-Sheng and Lin, Xin-Yu and Shen, Li-Tuo and Su, Wan-Jun and Jiang, Yun-Kun and Wu, Huaizhi and Zheng, Shi-Biao},
  title = {Improving macroscopic entanglement with nonlocal mechanical squeezing},
  journal = {Opt. Express},
  volume = {28},
  pages = {1492--1506},
  year = {2020},
  doi = {10.1364/OE.379058}
}

@article{Zhou2025,
  author = {Zhou, Meimei and Huang, Sumei and Deng, Li and Chen, Aixi},
  title = {Enhanced entanglement of two distant mechanical oscillators in a two-cascaded-cavity optomechanical system via optical parametric amplifier},
  journal = {Results Phys.},
  volume = {78},
  pages = {108501},
  year = {2025},
  doi = {10.1016/j.rinp.2025.108501}
}

@article{SerafiniLocal2005,
  author = {Serafini, Alessio and Adesso, Gerardo and Illuminati, Fabrizio},
  title = {Unitarily localizable entanglement of {Gaussian} states},
  journal = {Phys. Rev. A}, volume = {71}, pages = {032349}, year = {2005},
  doi = {10.1103/PhysRevA.71.032349}
}

@article{HyllusEisert2006,
  author = {Hyllus, P. and Eisert, J.},
  title = {Optimal entanglement witnesses for continuous-variable systems},
  journal = {New J. Phys.}, volume = {8}, pages = {51}, year = {2006},
  doi = {10.1088/1367-2630/8/4/051}
}

@article{GiedkeThree2001,
  author = {Giedke, G. and Kraus, B. and Lewenstein, M. and Cirac, J. I.},
  title = {Separability properties of three-mode {Gaussian} states},
  journal = {Phys. Rev. A}, volume = {64}, pages = {052303}, year = {2001},
  doi = {10.1103/PhysRevA.64.052303}
}

@article{Nordgren2022,
 author={Nordgren, Viktor and Leskovjanov{\'a}, Olga and Provazn{\'i}k, Jan and Johnston, Adam and Korolkova, Natalia and Mi{\v s}ta, Jr., Ladislav},
 title={Certifying emergent genuine multipartite entanglement with a partially blind witness},
 journal={Phys. Rev. A}, volume={106}, pages={062410}, year={2022}, doi={10.1103/PhysRevA.106.062410}
}

@misc{Yang2026,
 author={Yang, Yu and Wang, Yuhang and Du, Chunxiao and Zhang, Shikun and Qin, Zheng and Li, Rui and Li, Wenxiu and Zhang, Hao and Xiao, Zhisong},
 title={Full Inseparability and Genuine Multipartite Entanglement Coincide for Finite-Mode {Gaussian} States},
 year={2026}, eprint={2609.10984}, archivePrefix={arXiv}, primaryClass={quant-ph}
}

@article{Varga2013,
  author  = {Varga, Andreas},
  title   = {Computational issues for linear periodic systems: paradigms, algorithms, open problems},
  journal = {Int. J. Control},
  volume  = {86},
  number  = {7},
  pages   = {1227--1239},
  year    = {2013},
  doi     = {10.1080/00207179.2013.773088}
}

@misc{ShchukinVanLoock2026,
 author={Shchukin, Evgeny and van Loock, Peter},
 title={Separability rigidity of {Gaussian} states under positive domination},
 year={2026}, eprint={2609.36336}, archivePrefix={arXiv}, primaryClass={quant-ph}
}
\end{document}